\documentclass[aps,prd,reprint,onecolumn,11pt,nofootinbib,notitlepage]{revtex4-2}
\usepackage{amsmath,amssymb,bm,booktabs,array,graphicx,siunitx,microtype}
\usepackage{hyperref}
\usepackage{placeins}
\hypersetup{hidelinks}
\newcommand{\dd}{\mathrm{d}}
\newcommand{\as}{\alpha_s}

\newcommand{\sigh}{\widehat\sigma}

\begin{document}
\title{Flavor-Sector Competition and Interaction-Moment Compensation in a Restricted Semiclassical Description of QCD Instantons}

\author{Chih-Ting Lu}
\email{ctlu@njnu.edu.cn}
\affiliation{Department of Physics and Institute of Theoretical Physics, Nanjing Normal University, Nanjing, 210023, P. R. China}
\affiliation{Nanjing Key Laboratory of Particle Physics and Astrophysics, Nanjing, 210023, China}

\begin{abstract}
The low-mass isotropic excess reported by ATLAS motivates testing the fermionic structure of QCD instantons independently of their absolute production rate. We compare two leading zero-mode saturation structures within a common, restricted four-active-flavor semiclassical gluon-fusion kernel. The reference external-charm weight fraction rises from 18--20\% at 20 GeV to 46--55\% at 50 GeV. A projected fermionic color-orientation model can reverse the relative ordering. At a common temporal coordinate, the charm-mass-saturated structure has a smaller interaction insertion, whereas its own saddle yields a larger insertion. The positive contrast of approximately 1.5--1.6 in the tested factorized prescriptions is not reproduced by a size-dependent amplitude multiplicity estimate, exposing an ambiguity in interpreting such quantities as physical gluon counts. Hadronic weighting makes the flavor composition particularly sensitive to the low-energy region. We formulate a joint charm-tag and reconstructed event-scale test and identify the response and background information needed for flavor discrimination. These results characterize conditional weights and interaction functionals, not matched massive exclusive rates or a calibrated sensitivity to the ATLAS excess. 
\end{abstract}
\maketitle

\section{Introduction}\label{sec:intro}
Quantum chromodynamics (QCD) possesses a nontrivial vacuum structure that is not accessible through an ordinary expansion around the perturbative vacuum. Instantons, finite-action solutions of the Euclidean Yang--Mills equations, mediate tunneling between gauge field sectors of different topology~\cite{BPST,CDG1978,Schafer,Diakonov2003}. Their contribution to scattering is of particular interest because it links a non-perturbative gauge field configuration to a characteristic fermionic interaction. The axial anomaly and the index of the Dirac operator underlie this connection~\cite{Adler1969,BellJackiw1969,AtiyahSinger1968,tHooft}. In the massless limit, a unit-charge instanton requires the saturation of one chiral fermion bilinear for each fundamental Dirac flavor. The anti-instanton has the opposite chirality. However, a nonzero quark mass, allows a zero mode to be saturated without the corresponding external quark pair. This distinction between the fermionic structure of the transition and the number of particles in its final state is central to the present work.

The experimental search for instanton-induced scattering has a long history. At HERA, the virtuality of the quark participating in the instanton subprocess provides a hard scale that can suppress large instantons. The calculations of deep-inelastic scattering (DIS), comparisons with lattice results, and the QCDINS event generator established the basis for experimental studies of this regime~\cite{RingwaldDIS,RingwaldLattice,QCDINS}. Searches by H1 and ZEUS constrained instanton production in their respective DIS phase spaces~\cite{H1early,ZEUSinst,H1}. These constraints are not direct limits on on-shell gluon fusion at the LHC. The latter process is of special interest because smaller partonic energies can favor larger semiclassical rates, even though the associated soft hadronic final states are experimentally difficult to distinguish from ordinary QCD.

Progress in collider phenomenology has followed developments in the calculation of instanton-induced rates. The instanton--anti-instanton valley organizes interactions between the two semiclassical configurations~\cite{BalYung,KRvalley,Verbaarschot}, while resummed hard initial-state interactions provide an important suppression of large instanton contributions \cite{Mueller,KKS,KMS}. Khoze, Krauss and Schott (KKS) developed a proton-collider production framework and its event-generator implementation \cite{KKS}. Khoze, Milne and Spannowsky (KMS) evaluated the partonic master integral over the positive collective modes~\cite{KMS}. These approaches motivate searches for soft, approximately isotropic multiparticle events, including dedicated low-luminosity strategies~\cite{KKS,KMS,Amoroso}. Complementary proposals use rapidity gaps, central exclusive production, forward proton tagging, and jet correlations~\cite{Diff,CentralGK,Forward,Guin2026,RyskinKhoze2026}. A persistent difficulty is the strong sensitivity of absolute rates to semiclassical weight and to scale prescriptions~\cite{Mangano}. A flavor comparison within a common initial-state kernel therefore addresses a different question from the absolute production rate. Earlier collider studies have already exploited heavy-flavor displacement together with topology and track mass~\cite{Amoroso}. A recent overview explicitly highlights additional charm pairs as an instanton signature~\cite{RyskinKhoze2026}. Jet correlations and lattice information on sizes and separations in physical-mass $2+1$-flavor QCD provide a complementary direction~\cite{Guin2026}. 

This question has become particularly timely following the ATLAS search for low-mass isotropic events at $\sqrt{s}=13$ TeV~\cite{ATLAS}. Using $1.6\,\mathrm{nb}^{-1}$ of low-instantaneous-luminosity data, ATLAS reports a nominal $3.5\sigma$ excess and a fitted visible signal cross section of $2.4\pm0.7\,\mu\mathrm b$. The interpretation is limited by soft-QCD background modeling\footnote{Beyond the Standard Model contributions from low-mass dark showers to this excess have recently been studied in Ref.~\cite{Capolupo:2026hly}.}. The nominal signal simulation, based on SHERPA 3.0.1~\cite{Sherpa:2024mfk}, includes four external quark--antiquark pairs ($u,d,s,c$) and additional gluons, with a generated instanton-mass threshold of 20 GeV. The track-based requirement $10<S_T<20$ GeV, in contrast, selects a reconstructed scalar transverse-momentum sum, not the partonic instanton mass. Neither the observed topology nor the assumed flavor content of the signal simulation establishes the zero-mode structure of the excess. In its summary, ATLAS explicitly states: ``Further characterization of the heavy-flavor signature and mass spectrum of the signal process is required to verify the instanton hypothesis.''

The charm quark is a natural intermediate case between the nearly massless light flavors and a heavy flavor that cannot be resolved at the characteristic inverse instanton size. Mass saturation is already present in the instanton literature: KKS explicitly includes the possibility that a nonzero fermion mass replaces an external pair~\cite{KKS}. The finite-mass determinant of an isolated instanton has been studied across the light-mass and heavy-mass regimes~\cite{DHLMshort,DHLM}, and fermion correlations in interacting instanton--anti-instanton backgrounds have been investigated in the valley literature~\cite{GuidaKonishi,GuidaMagnoli}. However, an isolated determinant is not a cut-resolved massive scattering amplitude. In particular, the external overlap, the mass insertion, and their relative color-orientation dependence need not sample the same configurations. Zero-mode overlap studies in instanton ensembles also illustrate the relevance of relative orientation~\cite{SchaferLiquid,Schafer,Diakonov2003}. Here we retain four active flavors and ask how the two specified leading fermionic weights compete after integrating a common gluon-fusion kernel. Unlike the equal-size mass-insertion prescription itself, which is inherited from KKS, the object studied here is the energy-dependent ratio with separate sector-dependent stationary configurations and their fluctuation factors. The comparison is also distinct from the KMS calculation of a massless external-pair kernel: it isolates the change of the collective-coordinate measure when the charm quark overlap is replaced by the stipulated mass insertion.

Our analysis identifies three related effects. First, suppression of the external zero-mode overlap can make the charm quark mass term important even for partonic energies well above threshold. Sector-dependent collective-coordinate fluctuations substantially modify reduced saddle-point ratios. The mass running and a projected angular-overlap model further affect the conditional flavor composition. Second, the saturated weight has a smaller interaction insertion at the sampled common temporal coordinates, but the ordering is reversed when the two sectors select their own saddle-point configurations. This distinction explains the enhanced matched interaction response, which persists in the specified finite complex-time integration. A size-dependent multiplicity estimate from the semiclassical amplitude behaves differently, so the response cannot by itself be promoted to a physical gluon count. Third, the steep hadronic energy weighting enhances the relevance of low-energy massive dynamics. Taken together, these effects motivate the measurement of charm quark content differentially in an event-scale proxy rather than identifying the flavor structure through topology or multiplicity alone. Charm-hadron measurements and soft-vertex techniques provide starting points~\cite{ALICE,ALICEcorr,ATLASD,ATLASSV}, not calibrated responses for an instanton population.

This paper is structured as follows: Section~\ref{sec:theory} defines the two weights and their common kernel. Section~\ref{sec:partonic} explores their energy dependence, the mechanism behind the interaction contrast, and the sensitivity to fermionic assumptions. Sections~\ref{sec:hadronic} and~\ref{sec:heavy_flavor_measurement} discuss the hadronic weighting and the proposed flavor--event-scale measurement. The supporting derivations and numerical and statistical details are collected in Appendices~\ref{app:theory}--\ref{app:measurement}.

\section{Theoretical framework}\label{sec:theory}

\subsection{Charm zero-mode saturation}\label{sec:charm-saturation}
For a unit-charge isolated instanton, the massless Euclidean Dirac operator $\not D_E$ has one normalizable chiral zero eigenfunction $\psi_0$ per fundamental Dirac flavor (with reversed chirality for an anti-instanton) \cite{tHooft,AtiyahSinger1968,Schafer,Diakonov2003}. We denote the projector onto this state by $P_0=|\psi_0\rangle\langle\psi_0|$, with $\langle\psi_0|\psi_0\rangle=1$, and write $Q_0=1-P_0$. For one flavor of mass $m$, the unnormalized fermionic generating functional in this fixed gauge background, with independent Grassmann-valued spinor sources $\eta(x)$ and $\bar\eta(x)$ coupled to $\bar\psi$ and $\psi$, respectively, is
\begin{equation}
 Z[\bar\eta,\eta]=\det{}'M\,(m+\bar\eta P_0\eta)\exp(\bar\eta S_{\rm NZ}\eta),\qquad M=\not D_E+m .\label{eq:source}
\end{equation}
Here $\det{}'M$ is the regulated determinant of $M$ restricted to the nonzero-mode subspace of $\not D_E$. The nonzero-mode propagator $S_{\rm NZ}$ and the source contractions are defined by
\[
 S_{\rm NZ}=Q_0(M|_{Q_0})^{-1}Q_0,\qquad M^{-1}=P_0/m+S_{\rm NZ},
\]
where the inverse in $Q_0$ is extended by zero in $P_0$, and $\bar\eta K\eta=\int\dd^4x\,\dd^4y\,\bar\eta(x)K(x,y)\eta(y)$ for an operator $K$ (spin and color indices are contracted). The decomposition of the propagator into zero and nonzero modes is standard \cite{Brown1978,Schafer}. The massive isolated determinant is discussed in Refs.~\cite{DHLMshort,DHLM}. Equation~\eqref{eq:source} follows from $\det M=m\det{}'M$ and the nilpotency $(\bar\eta P_0\eta)^2=0$ for the rank-one projector. The factor $m$ survives if no external zero-mode pair is selected. The zero-mode source term instead saturates the pair without that explicit mass factor. The identity extends to $m=0$ by its polynomial limit, not by directly using $M^{-1}$ at $m=0$. This mechanism motivates two leading structures in gluon fusion (including their anti-instanton counterparts) \cite{KKS}:
\begin{align}
 I_4 &: gg\to(u\bar u)(d\bar d)(s\bar s)(c\bar c)+n_g g,\nonumber\\
 I_3 &: gg\to(u\bar u)(d\bar d)(s\bar s)+n_g g.\label{eq:primary_sectors}
\end{align}
The subscript counts external pairs. Both structures have $N_f=4$, with massless $u,d,s$ and nonzero $m_c$. We do not assume equal $n_g$ or exclude secondary charm from radiation. The classes are schematic primary structures, not experimentally exclusive final states.

Let $\rho,\bar\rho$ be the sizes of the instanton and anti-instanton and $R$ their Euclidean four-vector separation. At the most attractive relative color orientation, the massless fermionic overlap entering the leading scattering kernel is expressed in terms of a dimensionless conformal variable $z\ge1$ \cite{Verbaarschot,ShuryakVerbaarschot1992,RingwaldDIS,KKS,KMS}:
\begin{align}
 \zeta&=\frac{R^2+\rho^2+\bar\rho^2}{\rho\bar\rho},\quad z=\frac{\zeta+\sqrt{\zeta^2-4}}2,\nonumber\\
 \omega(z)&=\frac{3\pi}{8z^{3/2}}{}_2F_1\!\left(\tfrac32,\tfrac32;4;1-z^{-2}\right).\label{eq:omega}
\end{align}
Here ${}_2F_1(p,q;s;x)$ is the ordinary Gauss hypergeometric function (not the regularized function), defined for $|x|<1$ by \cite{DLMF}
\[
 {}_2F_1(p,q;s;x)=\sum_{n=0}^{\infty}\frac{(p)_n(q)_n}{(s)_n\,n!}x^n,\qquad
 (p)_n=\frac{\Gamma(p+n)}{\Gamma(p)}.
\]
In Eq.~\eqref{eq:omega}, its argument is $x=1-z^{-2}$, in $[0,1)$ at finite real $z\ge1$. It describes the conformal-separation dependence of the normalized massless overlap, with $\omega(1)=3\pi/8$ and $\omega\sim4z^{-3/2}$ at large separation. For complex time, we continue from this real branch as specified in Appendix~\ref{app:numerics}. Each external pair contributes $\omega^2$ in the leading prescription~\cite{KMS}. Following the equal-size mass insertion of Eq.~(59) in Ref.~\cite{KKS}, and stipulating a geometric continuation $\rho^2\to\rho\bar\rho$ to unequal sizes gives
\begin{equation}
 \mathcal K_4=\omega^8,\qquad \mathcal K_3=m_c^2\rho\bar\rho\,\omega^6,\qquad
 r_c=\frac{\mathcal K_3}{\mathcal K_4}=\frac{m_c^2\rho\bar\rho}{\omega^2}.\label{eq:weights}
\end{equation}
The essential competition is between a mass insertion and an overlap: the latter decreases rapidly with separation, so mass saturation can be important even when the dimensionless mass $m_c\rho$ is modest. A large $E/m_c$ alone does not ensure the dominance of external charm. The equal-size mass insertion is motivated for $m_c\rho\lesssim1$ \cite{KKS}. The low-energy region does need to satisfy this condition throughout. Equation~\eqref{eq:weights} retains a massless external overlap and is not a derived finite-mass cut. In an interacting valley, the full determinant and propagator, including nonzero-mode mixing and external-state matching, are required as shown in the Appendix~\ref{app:theory}.

\begin{figure}[!htbp]
\centering
\includegraphics[width=.98\linewidth]{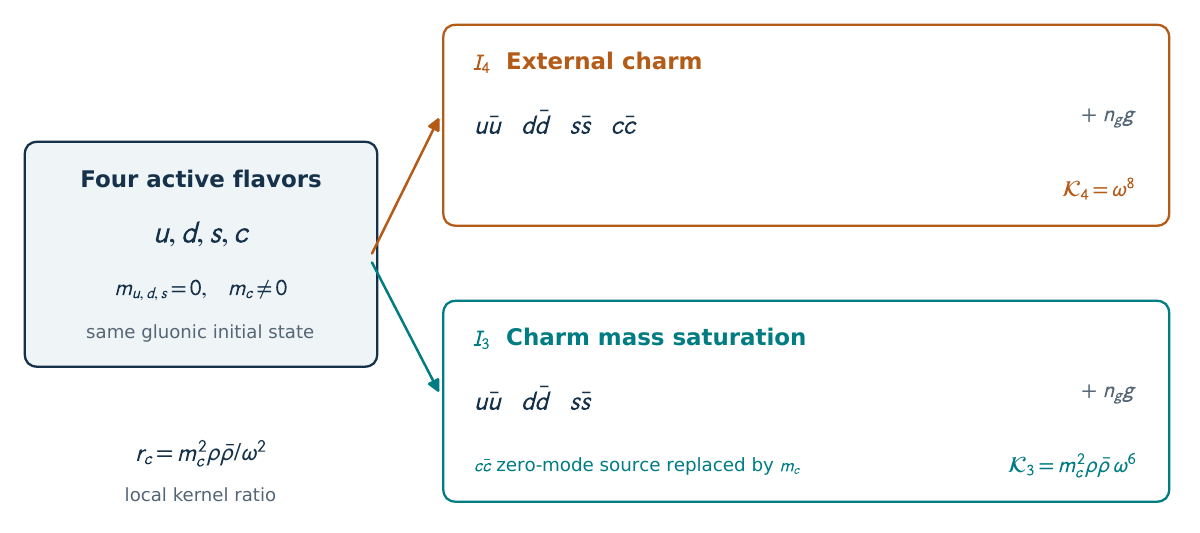}
\caption{Schematic of the two leading fermionic structures in the common gluon-fusion channel. The $I_4$ structure has an external charm zero-mode pair, whereas $I_3$ uses a charm mass insertion and has three external light-flavor pairs. The factors are those of Eq.~\eqref{eq:weights}, with a geometric unequal-size continuation. The gluonic multiplicities need not be equal. The drawing represents leading kernel structures, not exclusive detector final states or a probability branching diagram.}
\label{schematic_flavor}
\end{figure}

Figure~\ref{schematic_flavor} illustrates the distinction between the two leading zero-mode structures. The removal of the primary external charm pair is a change in the fermionic saturation mechanism within the same four-active-flavor theory. It is neither charm quark decoupling from the running coupling nor a veto on charm quark produced in subsequent radiation. The local ratio shown in the figure must be integrated with the collective-coordinate weights before it can be compared across energies.

\subsection{From local factors to integrated weights}\label{sec:restricted_framework}
The optical theorem relates the inclusive partonic cross section to the imaginary part of the forward on-shell $gg\to gg$ amplitude, $\hat\sigma=E^{-2}\operatorname{Im}\mathcal M_{ii}$, in the normalization of KMS, where $E=\sqrt{\hat s}$~\cite{KhozeRingwald1991,KKS,KMS}. The amplitude and its conjugate are represented by an instanton--anti-instanton valley. Its collective coordinates include the two sizes, their relative separation, and relative color orientation~\cite{BalYung,KRvalley,Verbaarschot,KMS}. We adopt the KMS common production kernel and replace its fermionic factor by each weight in Eq.~\eqref{eq:weights}. This replacement defines a relative-weight calculation. The optical theorem alone does not establish the corresponding massive cuts.

Our common reference uses $\mu_R=(\rho\bar\rho)^{-1/2}$, with four-flavor one-loop running,
\begin{align}
 A&=\frac{4\pi}{\as(\mu_R)}=\frac{4\pi}{0.416}+2\beta_0\ln\frac{\mu_R}{1\,\mathrm{GeV}},\nonumber\\
 m_c(\mu_R)&=m_0[\as(\mu_R)/\as(m_0)]^{12/25},\quad \beta_0=25/3,\quad m_0=1.273\,\mathrm{GeV}.\label{eq:rg}
\end{align}
The coupling boundary $\alpha_s(1\,\mathrm{GeV})=0.416$ is inherited from Eq.~(39) in~\cite{KMS}. $\beta_0=11-2N_f/3$ and the mass exponent is the one-loop QCD value $\gamma_0/(2\beta_0)$ with $\gamma_0=8$~\cite{RunDec,ChetyrkinMass}. Here, $m_0\equiv\overline m_c(\overline m_c)=1.273\,\mathrm{GeV}$ is the $\overline{\mathrm{MS}}$ charm reference mass, evaluated on its own scale. The fixed-insertion comparison uses this mass \cite{PDG} instead of $m_c(\mu_R)$ only in $\mathcal K_3$. Neither prescription implements charm decoupling~\cite{BW,CKS}.

We integrate the real sizes and spatial separation before treating the temporal direction by steepest descent. With $r_0=ER_0$, $r=E|\boldsymbol R|$, $a=\ln(\rho/\bar\rho)$ and $b_y=\ln(E^2\rho\bar\rho)$, the resulting positive-mode integral, adapted from~\cite{KMS}, is
\begin{align}
 G_j(r_0,E)&=C_{\rm inst}\int_{\mathcal D}r^2\dd r\,\dd a\,\dd b_y\,
 A^{21/2}V^{-7/2}\mathcal K_j e^{-A\mathcal S-H},\label{eq:G}\\
 \ln z&=\operatorname{arcosh}\left[\cosh a+\frac{r_0^2+r^2}{2e^{b_y}}\right],\quad H=\frac{e^{b_y}b_y\cosh a}{2A}.
\end{align}
Here $\mathcal S(z)=S_{I\bar I}/A$ is the normalized most-attractive valley action, given explicitly in Eq.~\eqref{eq:valley}, and $V=1-\mathcal S$ measures the interaction relative to the widely separated pair. The exponent $H$ represents the resummed hard-gluon exchange correction \cite{Mueller,KMS}. It suppresses large sizes in the domain used here. The dimensionless normalization is
\[
 C_{\rm inst}=\frac{\kappa^2\pi^4}{2^{17}}\sqrt{\frac{\pi}{3}},\qquad
 \kappa=0.0025\,e^{0.291746N_f},\qquad N_f=4 .
\]
The one-loop $\overline{\mathrm{MS}}$ instanton density has normalization $\kappa$ \cite{tHooft,Bernard1979,KMS}. Two densities and four external-gluon LSZ residues in the forward amplitude (two incident gluons in the transition and its conjugate) supply the power $A^{14}$. Integration over the seven relative-orientation Gaussian directions supplies $(AV)^{-7/2}$. Together with the size Jacobian and spatial solid angle, these give $A^{21/2}V^{-7/2}$ and $C_{\rm inst}$ (see Appendix~\ref{app:theory} for more details). This is the inherited KMS normalization, not a new massive-amplitude matching.

We call this reference prescription P2: the KMS kernel with the geometric scale and mass insertion, Gaussian relative-orientation factor, explicit real positive-mode integration and a separate temporal saddle for each sector. The label is specific to this work and encompasses both insertion-mass prescriptions in Eq.~\eqref{eq:rg}. For the primary comparison, we use the common size-restricted domain D4, defined by
\begin{equation}
 1/E\le\rho,\bar\rho\le 1/(1\,\mathrm{GeV}),\qquad r\ge0.\label{eq:D4}
\end{equation}
Thus, both sizes are restricted to inverse scales between $1$ GeV and $E$, while the spatial separation remains unbounded. Equivalently, with $L=\ln(E/\mathrm{GeV})$, the real size region is $|a|\le L$ and $|a|\le b_y\le 2L-|a|$. The lower size limit keeps both sizes at least $1/E$ (and hence $b_y\ge0$), and the upper size limit excludes inverse sizes below 1 GeV. These are stipulated common integration bounds, not a derivation of a physical threshold or a guarantee of semiclassical validity. For comparison with the KMS production rate, we also consider a different restricted domain, D1: $b_y\ge0$, $|a|\le8$, and $\alpha_s(\mu_R)\le0.6$, with $r\ge0$ (see Appendix~\ref{app:numerics} for more details). D1 is a reference integration region, not an alternative flavor theory.

In fixed real $r_0$, $G_3/G_4=\langle r_c\rangle_{4,r_0}$, where the average is normalized by $G_4$ in its positive real measure. However, the two weights select different temporal saddles. In the optical-theorem integral, the remaining factor is $e^{r_0}G_j(r_0,E)$~\cite{KMS}. Define $\mathcal F_j(r_0,E)=r_0+\ln G_j(r_0,E)$, and let $c_j(E)$ solve $\mathcal F'_j(c_j,E)=0$ with $k_j(E)=\mathcal F''_j(c_j,E)>0$, where primes denote derivatives with respect to $r_0$ at fixed $E$. Along the local vertical direction $r_0=c_j+it$, the quadratic exponent is $\mathcal F_j(c_j)-k_jt^2/2$. Its Gaussian integral defines the local sector weight
\begin{equation}
 \sigh_j^{\rm loc}=E^{-2}e^{\mathcal F_j(c_j)}\sqrt{2\pi/k_j}.\label{eq:sigma}
\end{equation}
The hat denotes a partonic quantity, $j=3,4$ labels the specified fermionic sector, and the superscript ``loc'' refers only to the temporal saddle approximation after the other real modes have been integrated. Since $G_j$, $c_j$ and $k_j$ are dimensionless, $\sigh_j^{\rm loc}$ has units of $E^{-2}$ in natural units. It is the magnitude associated with the local imaginary-contour contribution, not a certified exclusive partonic cross section. The two principal diagnostics of flavor composition are
\begin{equation}
 R_C=\frac{\sigh_3^{\rm loc}}{\sigh_4^{\rm loc}}=e^{\mathcal F_3(c_3)-\mathcal F_4(c_4)}\sqrt{k_4/k_3},\qquad F_4=\frac1{1+R_C}.\label{eq:integrated_ratio}
\end{equation}
The ratio cancels common normalization, but not sector-dependent sampling of sizes and separations. $F_4$ is a normalized leading-weight fraction, not a predicted event fraction.

\subsection{Why collective-coordinate fluctuations matter}\label{sec:local_gaussian}
A useful contrast to the positive-mode integral is a local saddle in all six coordinates $(c,b,a,\boldsymbol r)$, with $c=r_0$ and $b=b_y$. Let $X=AV$ and write the logarithmic weight as
\begin{equation}
 \mathcal L+\ell_j+B,\quad \mathcal L=c-A+X-H,\quad \ell_j=\ln\mathcal K_j,\quad B=14\ln A+\ln\mathcal O.\label{eq:local_logweight}
\end{equation}
The angular factor $\mathcal O$ multiplies the most attractive exponential. For KMS Gaussian $\mathcal O=(3/X)^{7/2}/(9\sqrt\pi)$~\cite{KMS}, while the KKS prescription uses the local angular action curvature~\cite{KKS}. We distinguish three Gaussian organizations, collectively denoted G0--G2, according to the function $\Phi_j$ made stationary: G0 uses $\Phi_j=\mathcal L$ (a common classical saddle), G1 uses $\Phi_j=\mathcal L+\ell_j$ (sector-dependent fermionic saddle) and G2 uses $\Phi_j=\mathcal L+\ell_j+B$ (full log weight). The entire integrand is evaluated at the respective stationary point $x_j^*$. Define $M_{\alpha\beta,j}=\partial_\alpha\partial_\beta\Phi_j|_{x_j^*}$ for coordinates $x=(c,b,a,\boldsymbol r)$ and
\[
 D_{cb,j}\equiv M_{cc,j}M_{bb,j}-M_{cb,j}M_{bc,j}.
\]
Thus, $D_{cb,j}$ (abbreviated $D_{cb}$ when the sector is implicit) is the signed determinant of the temporal--log-size Hessian block, not a separate fluctuation eigenvalue. With $h_{a,j}=-M_{aa,j}$ and $h_{r,j}=-M_{r_i r_i,j}$ (no sum over $i$) denoting positive stable curvatures at the symmetric saddle, the six-coordinate Gaussian magnitude is
\begin{equation}
 \sigh_j^{\rm G}=\frac{C}{E^2}\frac{(2\pi)^3e^{\mathcal L_j+\ell_j+B_j}}{\sqrt{|D_{cb,j}|}\sqrt{h_{a,j}}\,h_{r,j}^{3/2}}.\label{eq:full_gauss_bridge}
\end{equation}
Here $C=\kappa^2\pi^4/(288\,2^{14})$ is the common dimensionless normalization before spatial angular integration, distinct from $C_{\rm inst}$. The local weight uses the stationary exponent appropriate to the chosen organization for the Hessian and retains the remaining factors at the saddle. The curvature conventions, three angular treatments, and the two coupling anchors are specified in Appendix~\ref{app:theory}. The crucial point is that even factors common to the two integrands need not cancel when evaluated at their respective saddles. The local approximation is not truncated in its tangent directions. It does need to be equal to the finite-domain integral.

\section{Flavor-sector competition and interaction response}\label{sec:partonic}
\subsection{Energy dependence and the prefactor mechanism}\label{sec:conditional_flavor}

\begin{figure}[!htbp]
\centering
\includegraphics[width=.98\linewidth]{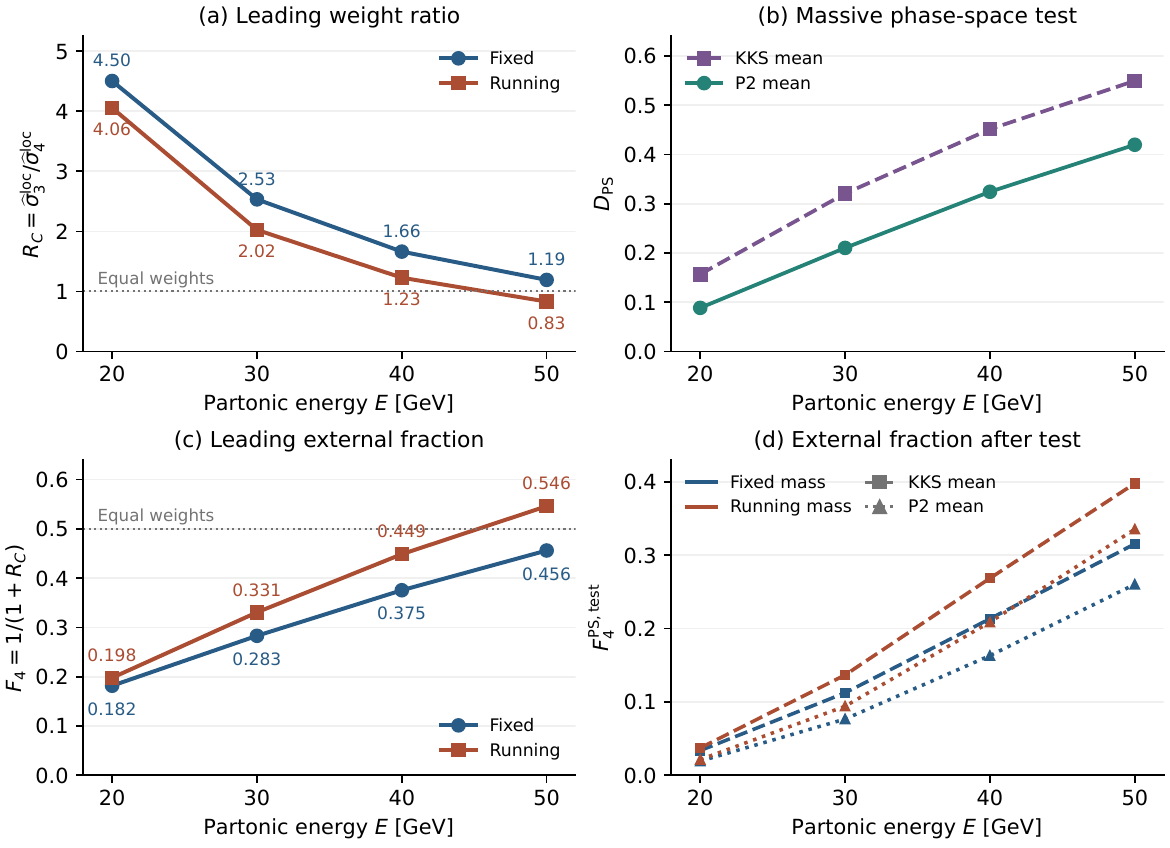}
\caption{Energy dependence of the two leading fermionic weights and their sensitivity to massive phase space. (a) Geometric P2 ratios $R_C=\sigh_3^{\rm loc}/\sigh_4^{\rm loc}$ for fixed and running charm quark insertion masses. (b) Massive-to-massless phase-space ratio $D_{\rm PS}$ averaged over stipulated Poisson laws with the KKS classical amplitude mean or P2 fixed-coordinate external insertion as mean. (c) Corresponding leading fractions $F_4=1/(1+R_C)$. Values are labeled at the four evaluated energies; dotted horizontal lines denote equal weights. (d) Fractions after multiplying the external weight alone by $D_{\rm PS}$. In (a,c,d), color denotes the insertion-mass prescription; line style in (d) denotes the stipulated mean. Connecting lines guide the eye; panels (b,d) are counterfactual tests, not matched massive corrections. The 20--30 GeV points stress the massless-overlap approximation.}
\label{flavor}
\end{figure}

Does a partonic energy well above the charm quark threshold guarantee an external charm quark pair? Equation~\eqref{eq:weights} suggests otherwise: the mass-saturated weight competes with a decreasing zero-mode overlap, rather than with the energy alone. Figure~\ref{flavor}(a) displays the ratio $R_C$ of the leading mass-saturated weight ($I_3$) to the external-charm weight ($I_4$) in the geometric P2 reference of Sec.~\ref{sec:restricted_framework}. The horizontal line $R_C=1$ separates saturation-dominated from external-charm-dominated weights. At $E=20$ GeV, the fixed and running insertion masses give $R_C=4.50$ and $4.06$, respectively: saturation is favored by roughly a factor of four. At 50 GeV, the corresponding ratios are 1.19 and 0.83. The weights are now comparable, and their ordering depends on how the charm quark mass is evaluated. Panel (c) shows the same result as a normalized external fraction $F_4=1/(1+R_C)$, with equal weights at $F_4=1/2$. The fraction rises from 0.182 to 0.456 for the fixed mass and from 0.198 to 0.546 for the running mass. These are conditional weights, not physical event fractions; panels (b) and (d) show a separate massive phase-space diagnostic discussed in Sec.~\ref{sec:mass_angular}.

The trend in panels (a,c) reflects the interplay of the characteristic instanton size and separation. Smaller sizes at higher energy tend to reduce $m_c^2\rho\bar\rho$, and running mass further reduces this factor. The change in $\omega(z)$ and the integration over collective coordinates also enter the ratio. This behavior is consistent with the size and fermionic-overlap dependence underlying instanton production~\cite{KKS,KMS,Schafer}, but does not establish a physical charm quark threshold. At the fixed remaining kernel, the fixed-mass saturated weight scales as $m_0^2$. Its ratio to the external weight still depends on the sampled configurations.

To isolate the role of these configurations, consider the classical equal-size KKS saddle~\cite{KKS}. Denote its size by $\rho_*=\bar\rho_*$ and its separation by $R_*$. The star refers to the common classical saddle, before promoting either fermionic factor in the stationary exponent. With $\chi_*=R_*/\rho_*$, the conformal ratio there is $z_*=(2+\chi_*^2+\chi_*\sqrt{4+\chi_*^2})/2$ [Eq.~\eqref{eq:omega} and the equal-size geometry]. Evaluating the mass insertion and overlap at that same point gives the common-saddle transfer
\[
 R_C^{\rm KKS-C}=\frac{m_{c,*}^2\rho_*^2}{\omega^2(z_*)}.
\]
Here $m_{c,*}=m_0$ for the fixed mass or $m_c(\mu_R=1/\rho_*)$ for the running mass. This transfer follows the leading mass-saturation structure of Eq.~(59) in Ref.~\cite{KKS}, with four active flavors retained in both weights. It tracks the integrated P2 reference to about 5\% (see Appendix~\ref{app:numerics} for more details). For example, the classical size decreases from $0.638\,\mathrm{GeV}^{-1}$ at 20 GeV to $0.313\,\mathrm{GeV}^{-1}$ at 50 GeV. The common-saddle transfer is not a separate massive cross-section calculation.

A different question is how the ratio changes if each fermionic weight can shift the saddle. Recall that G1 denotes the sector-specific stationary exponent $\mathcal L+\ell_j$ in Sec.~\ref{sec:local_gaussian}. The density and angular factors are evaluated in its saddle rather than included in its stationary equation. Define the reduced ratio $R_C^{\rm red}$ from the same G1 stationary points using only the $(c,b)$ Gaussian magnitude, with the spectator factors held common. Explicitly, writing $L_j^*=(\mathcal L+\ell_j)|_{\rm G1,j}$,
\[
 R_C^{\rm red}=e^{L_3^*-L_4^*}\sqrt{|D_{cb,4}|/|D_{cb,3}|}.
\]
The completed ratio is $R_C^{\rm G1}=\sigh_3^{\rm G}/\sigh_4^{\rm G}$, with both six-coordinate weights evaluated in G1 [Eq.~\eqref{eq:full_gauss_bridge}]. Their relation isolates the missing density, angular, and stable-mode factors:
\begin{equation}
 \frac{R_C^{\rm G1}}{R_C^{\rm red}}=e^{B_3-B_4}\left(\frac{h_{r,4}}{h_{r,3}}\right)^{3/2}\sqrt{\frac{h_{a,4}}{h_{a,3}}}.\label{eq:ratio_bridge}
\end{equation}
The origin of these factors is the collective-coordinate measure and the Gaussian expansion used in the valley approach~\cite{Bernard1979,KKS,KMS}. 

For the comparison, the KKS-anchor denotes the reconstructed four-flavor one-loop gauge coupling $A_{\rm KKS}(\mu_R)=4\pi/0.119+2\beta_0\ln(\mu_R/M_Z)$, with $M_Z=91.1876$ GeV, following the boundary convention of Eq.~(40) in Ref.~\cite{KKS}. The KKS-orientation denotes its angular Gaussian curvature, 
\[
 \mathcal O_{\rm KKS}=\frac{3\sqrt3}{\pi^4}\left[\frac{\alpha_s\chi}{(2+\chi^2)\mathcal S'_\chi}\right]^{7/2},\qquad \chi=R/\rho\quad(\rho=\bar\rho).
\]
Here $\mathcal S'_\chi=d\mathcal S/d\chi$ on the equal-size geometry. For unequal sizes, the adopted continuation uses $\chi_{\rm eff}^2=\zeta-2$ (see Appendix~\ref{app:theory} for more details). These two labels specify independent choices, not different active flavors or a threshold-matched coupling. The running insertion mass itself retains Eq.~\eqref{eq:rg}.

\begin{figure}[!htbp]
\centering
\includegraphics[width=.98\linewidth]{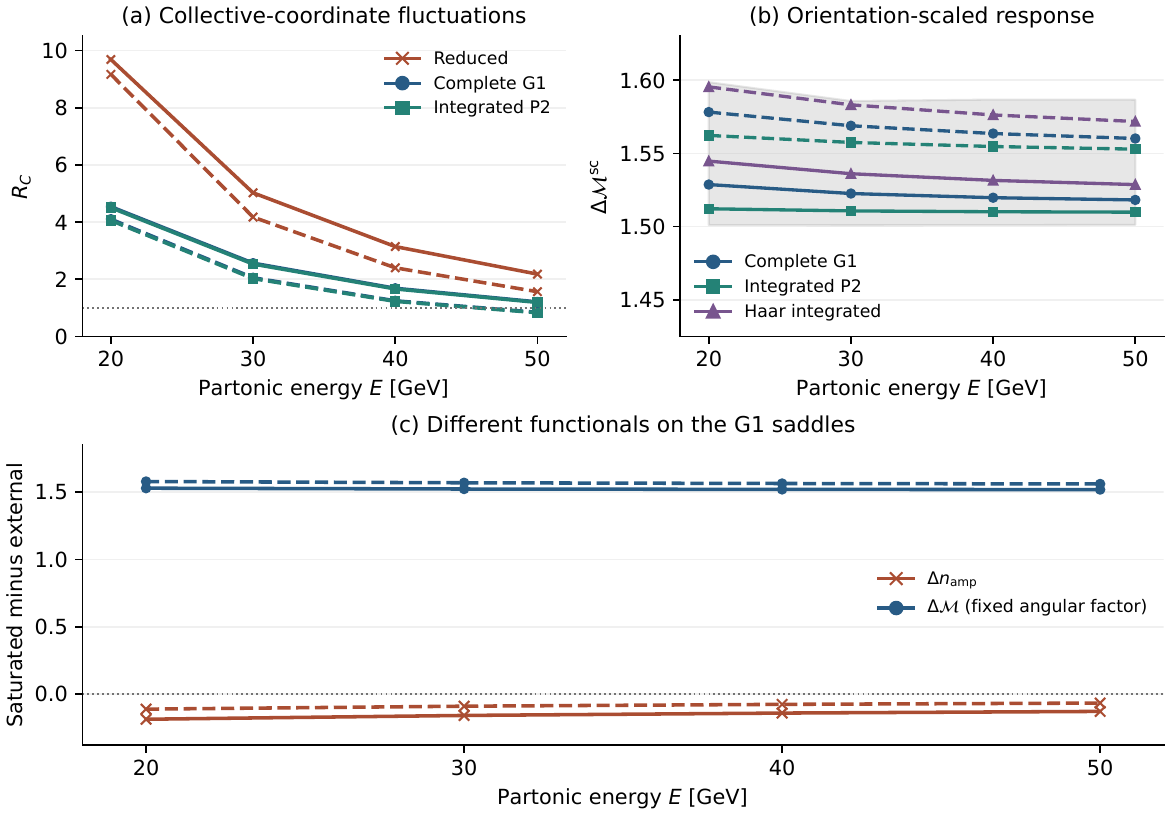}
\caption{Relative-weight and interaction-response comparisons. (a) Reduced and completed G1 ratios with the KKS gauge coupling anchor and KKS angular curvature, compared with the integrated P2 reference. The horizontal line denotes equal weights. (b) Orientation-scaled contrasts $\Delta\mathcal M^{\rm sc}$ for complete G1 with those KKS choices, integrated P2, and the integrated factorized Haar prescription (normalized relative $SU(3)$ orientation average) with the P2 coupling anchor. The shaded region spans the specified factorized comparisons and both mass prescriptions, not a physical error band. (c) Difference of amplitude-size estimates $\Delta n_{\rm amp}$ and fixed-angular matched responses $\Delta\mathcal M$ at the same sector-specific G1 configurations used in (a). The horizontal line marks zero contrast. Solid and dashed lines denote fixed and running insertion masses, respectively. All curves join evaluated benchmarks.}
\label{cross_kernel}
\end{figure}
Figure~\ref{cross_kernel}(a) illustrates the relevant effects. At 20 GeV with fixed mass, $R_C^{\rm red}=9.68$ becomes $R_C^{\rm G1}=4.54$, close to the P2 ratio 4.50. The combined density and the angular spectator factor is 0.544, and the spatial factor is 0.866; the asymmetric-size factor is 0.995. Thus, angular and spatial fluctuations explain most of the reduction. At 50 GeV with running mass, the reduced ratio is 1.57, but the completed and integrated ratios are 0.846 and 0.831, respectively. Restoring factors even reverses the favored sector. This mechanism reflects different sampling of the collective coordinates, not an adjustment of the absolute production normalization.

Among the eight benchmarks, the completed G1 ratios in this comparison differ from P2 by 0.79--1.72\%. Varying the coupling anchor, angular treatment, and saddle organization within the broader factorized family gives a maximum ratio spread of 13.22\% at fixed energy and insertion mass. This is the spread of specified calculations, not an uncertainty on a physical exclusive fraction. In particular, it does not cover changing the fermionic angular factor, as we discuss below. The complete comparison is shown in Appendix~\ref{app:numerics}.

\subsection{Why the interaction response differs between sectors}\label{sec:primary_counts}
Replacing an external charm quark pair with a mass insertion removes two primary quarks in the leading counting picture. Does the interaction change in a way that compensates for this difference? KMS relates the powers of the interaction potential to a gluonic expansion in the optical-theorem representation~\cite{KMS}. Here, we examine the associated mathematical response without assuming that it defines a physical multiplicity law for the two stipulated sectors.

At fixed real temporal coordinate $c=ER_0$, define the positive-mode measure $d\Gamma=r^2\,dr\,da\,db_y$ on D4 and the unnormalized sector integrands
\[
 W_j(c;r,a,b_y)=C_{\rm inst} A^{21/2}V^{-7/2}\mathcal K_j e^{-A\mathcal S-H},
 \qquad G_j(c,E)=\int_{\mathcal D}d\Gamma\,W_j.
\]
Thus, $W_3$ and $W_4$ differ only in the respective factors $\mathcal K_3$ and $\mathcal K_4$ of Eq.~\eqref{eq:weights}. For a function $Y$, we write $\langle Y\rangle_{j,c}=G_j^{-1}\int_{\mathcal D} d\Gamma\,W_jY$. Introduce a dimensionless fugacity $\xi$ by $e^X\to e^{\xi X}$, $X=AV$, with a fixed angular factor. The KMS-type insertion at fixed temporal coordinate is
\begin{equation}
 n_j(c)=\left.\partial_\xi\ln G_j(c;\xi)\right|_{\xi=1}=\langle X\rangle_{j,c},\qquad \bar n_{g,j}=n_j(c_j).\label{eq:gluon_moment}
\end{equation}
Here, $\bar n_{g,j}$ labels an insertion in the respective real saddle, not a measured gluon multiplicity. In a shared $c$, the identity $W_3=r_cW_4$ implies $n_3(c)=\langle r_cX\rangle_{4,c}/\langle r_c\rangle_{4,c}$. Define $\Delta n_g=\bar n_{g,3}-\bar n_{g,4}$ and the covariance in the external-sector measure in its own saddle, $\operatorname{Cov}_{4,c_4}(r_c,X)=\langle r_cX\rangle_{4,c_4}-\langle r_c\rangle_{4,c_4}\langle X\rangle_{4,c_4}$. This gives the exact decomposition within the reference positive-mode prescription,
\begin{equation}
 \Delta n_g=\underbrace{\frac{\operatorname{Cov}_{4,c_4}(r_c,X)}{\langle r_c\rangle_{4,c_4}}}_{\text{reweighting at }c_4}+\underbrace{n_3(c_3)-n_3(c_4)}_{\text{saddle displacement}}.\label{eq:moment_split}
\end{equation}

\begin{figure}[!htbp]
\centering
\includegraphics[width=.98\linewidth]{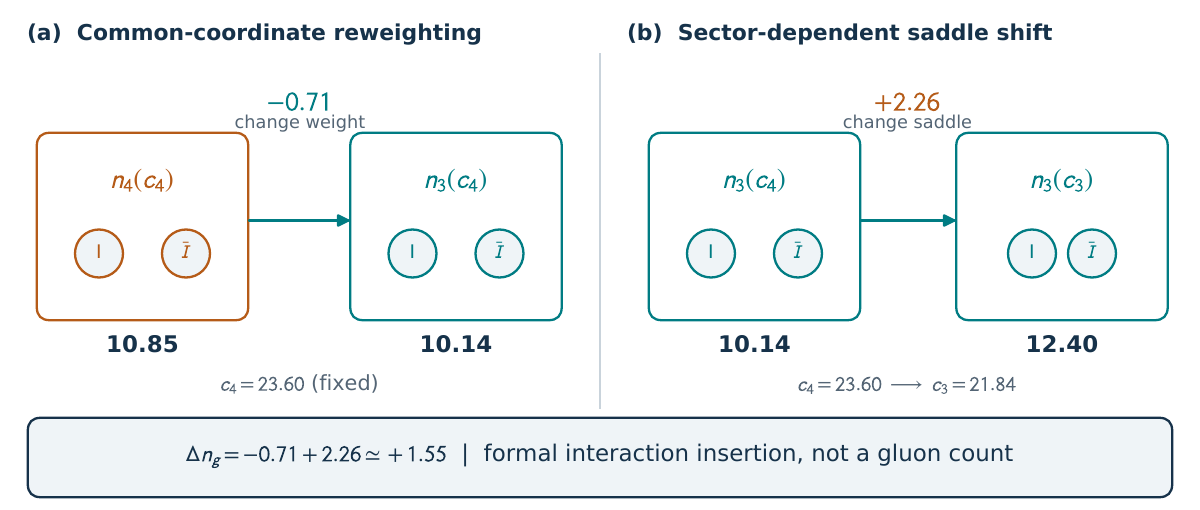}
\caption{Mechanism of the interaction-moment contrast at the 50 GeV fixed-mass P2 reference. Panel (a) changes the positive-mode weight from $I_4$ to $I_3$ at common temporal coordinate $c_4$, while panel (b) shifts to the $I_3$ saddle $c_3$. The annotated insertions and their differences are rounded values from the existing reference calculation. The instanton--anti-instanton pictograms show temporal separation schematically, not the full collective-coordinate geometry. The sum is the formal insertion contrast of Eq.~\eqref{eq:moment_split}, not a mean number of emitted gluons.}
\label{schematic_saddle}
\end{figure}

The two terms in Eq.~\eqref{eq:moment_split} have different physical meanings, as illustrated in Fig.~\ref{schematic_saddle}. At fixed temporal coordinate, the fermionic kernel changes the distribution of the remaining positive modes. Re-optimizing the temporal coordinate then changes the weighted interaction again. The pictograms indicate the change of temporal separation only and do not depict real-time trajectories or fixed spatial configurations. This is a reorganization of the semiclassical integral, not a conversion of quarks into gluons in individual events.

\begin{figure}[!htbp]
\centering
\includegraphics[width=.98\linewidth]{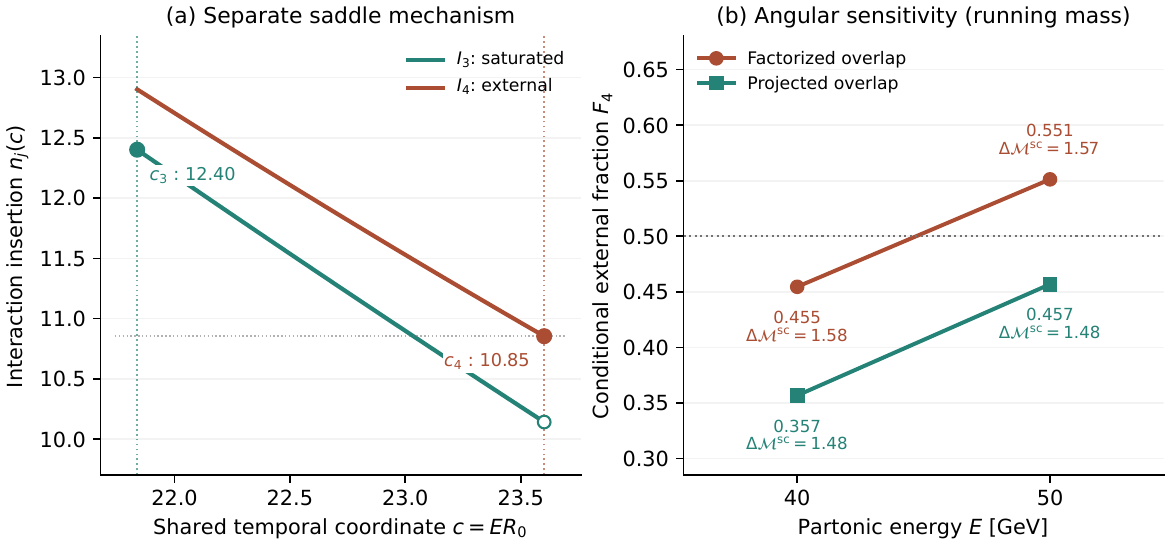}
\caption{Physical origin and angular sensitivity of the interaction contrast. (a) Fixed-mass P2 insertions at 50 GeV as functions of a shared real temporal coordinate. Filled markers denote $n_3(c_3)$ and $n_4(c_4)$; the open marker is $n_3(c_4)$, isolating the common-coordinate reweighting term in Eq.~\eqref{eq:moment_split}. The vertical dotted lines mark the sector-dependent saddles. (b) Running-mass external fraction at 40 and 50 GeV, using the same factorized bosonic angular interaction with either orientation-independent or projected fermion overlaps. The labels give $F_4$ and the corresponding orientation-scaled contrast $\Delta\mathcal M^{\rm sc}$. The horizontal line is $F_4=1/2$. Connecting lines are guides between calculated points.}
\label{compensation}
\end{figure}

Figure~\ref{compensation}(a) makes the two competing effects visible at 50 GeV (fixed insertion mass). Both insertions decrease with the shared temporal separation in the displayed interval, and the $I_3$ curve lies below the $I_4$ curve. At the external-sector saddle $c_4=23.60$, $n_3(c_4)=10.14$ is smaller than $n_4(c_4)=10.85$: reweighting towards weaker overlap reduces the interaction insertion by 0.71. The saturated sector selects a smaller coordinate $c_3=21.84$, where $n_3(c_3)=12.40$. The change of configuration contributes $+2.26$, more than compensating the first effect and giving a net $\Delta n_g\simeq1.55$. At the eight primary points, the two terms range from $-0.82$ to $-0.63$ and from $+2.21$ to $+2.37$. The result is therefore not a fixed-configuration exchange of two quarks for gluons, but a consequence of sector-dependent optimization. The sign at common coordinates is a sampled result, and the split depends on the reference coordinate. It is not an event-by-event energy transfer.

To compare different Gaussian organizations and the positive-mode-integrated reference on the same footing, we also differentiate the entire sector weight, including its moving saddle and curvature,
\begin{equation}
 \mathcal M_j=\left.\frac{d}{d\xi}\ln\sigh_j(\xi)\right|_{\xi=1},\qquad \Delta\mathcal M=\mathcal M_3-\mathcal M_4.\label{eq:matched_response}
\end{equation}
Here $\sigh_j(\xi)$ denotes the stipulated local or integrated weight continued in the fugacity, i.e. Eq.~\eqref{eq:sigma} or Eq.~\eqref{eq:full_gauss_bridge} with the corresponding prescription. This matched response differs from a fixed-coordinate insertion. We further define the orientation-scaled response $\mathcal M_j^{\rm sc}$ by the same total derivative but with the angular interaction scaled together with the most-attractive interaction. Its contrast is $\Delta\mathcal M^{\rm sc}=\mathcal M_3^{\rm sc}-\mathcal M_4^{\rm sc}$. For the two Gaussian angular prescriptions used here, the scaling multiplies their angular prefactor by $\xi^{-7/2}$, so that $\mathcal M_j^{\rm sc}=\mathcal M_j-7/2$ and the contrast is unchanged. For the direct Haar average $J(X)=\int d\Omega\,e^{Xf(O)}$ over relative color orientations, this constant shift is not appropriate: the entire angular exponential becomes $J(\xi X)$ (the normalized measure and $f$ are specified in Sec.~\ref{sec:mass_angular}). Figure~\ref{cross_kernel}(b) compares the resulting contrasts: all three illustrated prescriptions remain positive (about 1.50--1.60 across the tested factorized family). The relative insensitivity is notable because the absolute response depends on the definition of angular scaling.

Within the specified finite complex-time integration with fixed angular factor, the positive contrast also persists. For a half-width $T$ in dimensionless temporal units, let $J_j(T,\xi;c)=\int_{-T}^{T}dt\,e^{c+it}G_j(c+it;\xi)$. We distinguish the response $\mathcal M_j^{\rm fix}=\partial_\xi\ln J_j(T,\xi;c)|_{\xi=1,c=c_j}$ at fixed center from $\mathcal M_j^{\rm mov}=d\ln J_j(T,\xi;c_j(\xi))/d\xi|_{\xi=1}$ on the reoptimized vertical path. The latter includes motion of the endpoints (see Appendix~\ref{app:numerics} for more details). On this moving path with $T=20$, the D4 response contrasts are 1.515--1.568 over 20--50 GeV, within 0.4\% of the corresponding local Gaussian. This is evidence beyond the local temporal approximation, not a determination of the global integration cycle. Appendix~\ref{app:numerics} gives the analytic continuation and numerical checks.

How should the enhanced response be interpreted? For a formal count $N_j=2j+\bar n_{g,j}$, with $2j$ the number of primary quarks and antiquarks, define $\Delta N=N_3-N_4$. Its fractional change relative to the external sector is
\begin{equation}
 \frac{\Delta N}{N_4}=\frac{-2+\Delta n_g}{8+\bar n_{g,4}}.\label{eq:parton_compensation}
\end{equation}
The same counting identity holds on replacing the two insertions by their matched responses throughout the numerator and denominator. The interaction-based deficits are about 2--4\% in the specified comparisons. By contrast, KKS derives a size-dependent estimate of the mean gluon number from its production amplitude \cite{KKS} (Eq.~(42)), $n_{\rm amp}=u_\rho^2\ln u_\rho/(2A)$, with $u_\rho=E\rho$ at equal sizes. Evaluated at the same sector-specific G1 configurations, it gives the contrast $\Delta n_{\rm amp}=n_{{\rm amp},3}-n_{{\rm amp},4}$. Figure~\ref{cross_kernel}(c) shows that this contrast is slightly negative (about $-0.19$ to $-0.07$), whereas the fixed-angular matched response remains near $+1.5$. With the KKS coupling anchor and angular prescription, the amplitude-based count deficit $(-2+\Delta n_{\rm amp})/(8+n_{{\rm amp},4})$ is 12.5--14.3\%. These are inequivalent mathematical functionals of the same saddle configurations, not errors on a single physical observable.

This distinction also matters for the interaction expansion itself: a positive first response is insufficient for a probability interpretation. In the separate D1 external-sector benchmark (size domain $b_y\ge0$, $|a|\le8$, $\alpha_s(\mu_R)\le0.6$) at 50 GeV, fixed Gaussian angular factor and $T=60$, the seventh normalized expansion coefficient is approximately $-0.00902$. The numerical scope and the still-unresolved absolute KMS moment discrepancy are documented in Appendix~\ref{app:numerics}. Neither functional establishes a physical multiplicity distribution, charged-track multiplicity or detector-level topology.

\subsection{Which physical assumptions can change the flavor composition?}\label{sec:mass_angular}
The agreement of the factorized ratios does not test the fermionic color-orientation dependence. To make this issue explicit, let $\Omega\in SU(3)$ denote the relative orientation of the two gauge configurations and $O$ its upper-left $2\times2$ block in the chosen instanton embedding. The Haar measure $d\Omega$ is the normalized group-invariant measure, $\int d\Omega=1$. KMS uses the bosonic factorization $Xf(O)$ motivated by the dilute dipole interaction~\cite{KMS,Verbaarschot}. The direct Haar integral in this work is
\[
 J(X)=\int_{SU(3)}d\Omega\,e^{Xf(O)},\qquad
 f(O)=\frac{2|\operatorname{tr}O|^2-\operatorname{tr}(OO^\dagger)}{6}.
\]
The corresponding angular factor multiplying the most-attractive exponential is $e^{-X}J(X)$. It retains finite-$X$ orientation dependence instead of imposing the asymptotic Gaussian power everywhere. Standard Haar averaging and unitary-subblock constructions are discussed in Refs.~\cite{Mezzadri,ZyczkowskiSommers2000}. The specific reduction and asymptotic limit used here are given in Appendix~\ref{app:theory}. Direct integration of this stipulated $f$ does not establish the exact bosonic action for arbitrary orientation.

Dilute zero-mode overlaps depend on the relative color orientation and separation direction \cite{ShuryakVerbaarschot1991,Schafer,SchaferLiquid}. In an aligned frame, our projected model introduces the factor $h(O)=|\operatorname{tr}O|^2/4$ in the squared overlap. Its quasi-zero-mode determinant motivates $\mathcal K_3h^3$ and $\mathcal K_4h^4$, with angular integrals $J_j(X)=\int d\Omega\,h^j(O)e^{Xf(O)}$. Since $0\le h\le1$, the fourth power is suppressed more strongly away from the attractive orientation. At $X=0$, the exact projected-model ratio is $J_3(0)/J_4(0)=2$, whereas strong attraction localizes the integral near $h=1$ and $J_3/J_4\to1$ (see Appendix~\ref{app:theory} for more details). These limits explain why different numbers of external pairs can alter the relative orientation weights. The projected polynomial is not the full nonzero-mode determinant or a derivation of massive cuts~\cite{DHLM,GuidaKonishi}.

Figure~\ref{compensation}(b) compares the two angular models with the running mass and the same P2 coupling anchor. With orientation-independent fermionic factors, $F_4=0.455$ at 40 GeV and 0.551 at 50 GeV. The projected model reduces them to 0.357 and 0.457: the 50 GeV point now lies below the equal-weight line. The labels also show that the orientation-scaled response changes only from 1.58 to 1.48 at 40 GeV and from 1.57 to 1.48 at 50 GeV. Thus, the flavor ordering can change while the matched response retains its positive sign. The conditional composition is considerably more sensitive to this projected overlap than the interaction contrast. The extrapolation of the dilute overlap to all separations and the factorized bosonic action are assumptions, so the change is not a new physical uncertainty envelope.

The insertion mass is another important physical input. Fixed versus running masses change the P2 ratio by 11--43\% relative to the running reference. Changing the mass scale by $1/\sqrt2$ or $\sqrt2$ shifts the ratio at the ten-to-seventeen-percent level. The two-loop running-only comparisons depend on the coupling boundary and on whether the gauge kernel changes with the mass. The matched interaction contrast remains positive in the tested variants. These sensitivities, based on standard QCD mass running \cite{RunDec,ChetyrkinMass}, are distinct from higher-order density matching and flavor decoupling \cite{BW,CKS}. Appendix~\ref{app:numerics} gives the common-domain comparison.

Finally, a massive external pair consumes part of the energy available to a high-multiplicity final state even well above threshold. The massless overlap in Eq.~\eqref{eq:weights} does not supply this kinematic restriction. To illustrate it separately, denote by $K_N(E)=\Phi_N(E;m_0,m_0,0,\ldots,0)/\Phi_N(E;0,\ldots,0)$ the ratio of integrated Lorentz-invariant phase spaces for $N$ labeled partons, with identical constant amplitudes in the two tests. In the recursive construction, $s_c=(p_c+p_{\bar c})^2$ and $s_X=(\sum_{i\ne c,\bar c}p_i)^2$ denote the charm-pair and recoil-cluster invariant masses squared. The recursive invariant-mass construction of phase space follows Ref.~\cite{BycklingKajantie1969}. Its application to this pair is given in Appendix~\ref{app:numerics}. Define the dimensionless phase-space diagnostic
\[
 D_{\rm PS}(E;\mu)=\sum_{n=0}^{60} e^{-\mu}\frac{\mu^n}{n!}K_{8+n}(E).
\]
The stipulated Poisson law has mean $\mu$ given either by the common classical KKS amplitude-size estimate or by the P2 external insertion $n_4(c_4)$. The kinematic charm mass remains $m_0$ for both insertion prescriptions. These means are used only to weight the phase-space test. Figure~\ref{flavor}(b) shows $D_{\rm PS}\simeq0.09$--$0.16$ at 20 GeV and 0.42--0.55 at 50 GeV. If only the external leading weight is multiplied by this factor, the resulting conditional fraction is
\begin{equation}
 F_4^{\rm PS,test}=\frac{D_{\rm PS}}{D_{\rm PS}+R_C}.\label{eq:ps_counterfactual}
\end{equation}
Figure~\ref{flavor}(d) then gives external fractions of about 0.019--0.037 at 20 GeV and 0.260--0.398 at 50 GeV, compared with the leading fractions in panel (c). This contrast shows how a substantial kinematic sensitivity can remain at high total energy when many particles share that energy. Neither Poisson law nor the multiplicative change (with the saddles and saturated weight held fixed) is a matched massive correction or bound. The real-saddle diagnostics also indicate that $m_cR$ is not uniformly small at the lowest energies (see Appendix~\ref{app:numerics} for more details). The limitations of the massless overlap therefore become especially important upon hadronic weighting.

\section{Hadronic implications}\label{sec:hadronic}
\subsection{Composition versus normalization}
\begin{figure}[!htbp]
\centering
\includegraphics[width=.98\linewidth]{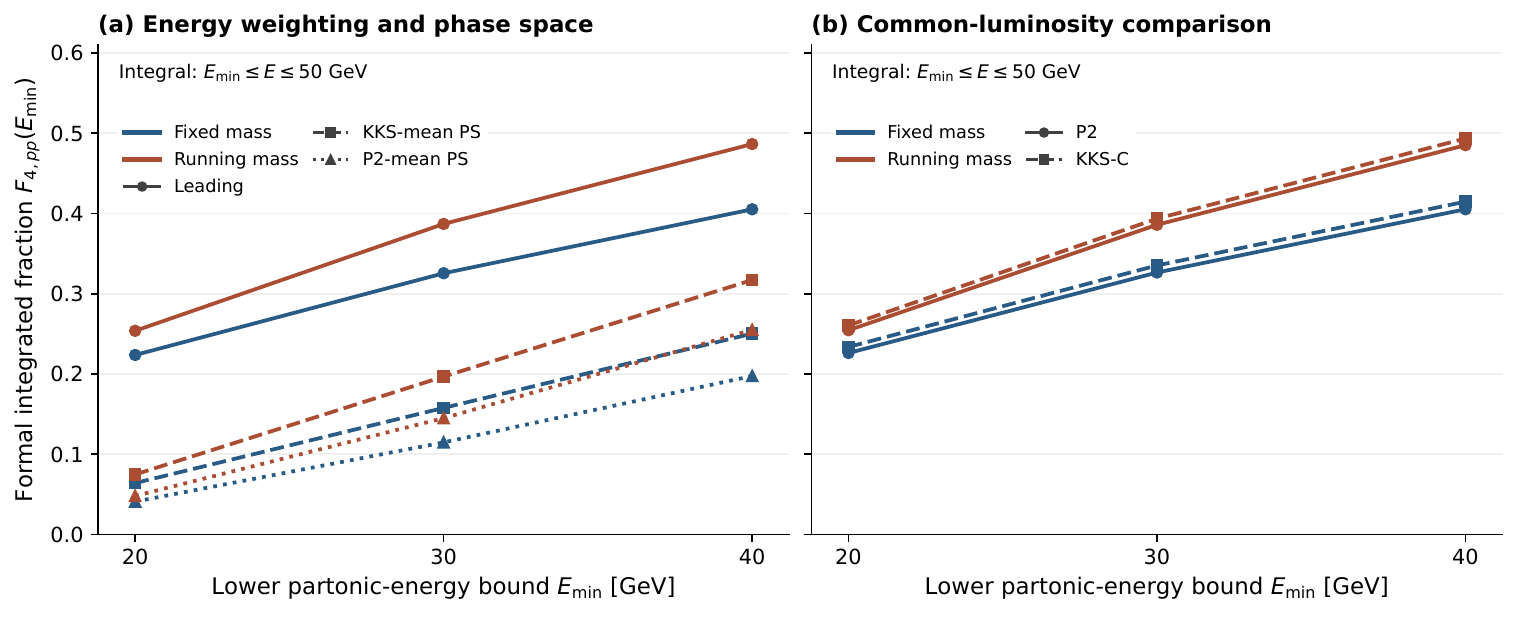}
\caption{Formal integrated external-charm fraction $F_{4,pp}(E_{\min})$ over $E_{\min}\le E=\sqrt{\hat s}\le50$ GeV, at $\sqrt{s}=13$ TeV. The horizontal coordinate is the lower \emph{partonic} integration bound; every point is an interval integral. (a) Leading node-dependent sparse-luminosity weights (solid) and postfold phase-space counterfactuals with KKS-mean (dashed) and P2-mean (dotted) $D_{\rm PS}$. (b) KKS-C transfer and P2 weights using identical sparse luminosities and the KKS tabulated inverse-size scale (local-power interpolation for the KKS rate). Blue denotes fixed and orange running insertion mass. Neither panel is a selected-event fraction or a detector-level threshold scan.}
\label{hadronic}
\end{figure}

To explore the implications of the partonic competition of Fig.~\ref{flavor} for proton--proton collisions, we apply the stated gluon-luminosity prescriptions to the conditional weights. Let $s$ be the squared proton--proton center-of-mass energy, $E=\sqrt{\hat s}$ the partonic transition energy, and $\tau=E^2/s=x_1x_2$ for the on-shell gluon initial state. At a factorization scale $Q(E)$ common to both sectors, the usual ordered-beam gluon luminosity \cite{CampbellHustonStirling,KKS,KMS} gives the formal spectrum
\begin{align}
 \frac{d\sigma_j^{pp}}{dE}&=\frac{2E}{s}\mathcal L'_{gg}(\tau,Q)\sigh_j^{\rm loc}(E),\label{eq:hadron_spectrum}\\
 \mathcal L'_{gg}(\tau,Q)&=\int_\tau^1\frac{dx}{x}\,g(x,Q)g(\tau/x,Q).\label{eq:hadron_lumi}
\end{align}
Here $g(x,Q)$ is the gluon parton distribution function (PDF), not the momentum-weighted density $xg(x,Q)$, and $Q$ is distinguished from the renormalization scale $\mu_R$ of the instanton kernel. Define the integrated formal weights and their normalized composition by
\[
 \Sigma_j(E_{\min})=\int_{E_{\min}}^{50\,\mathrm{GeV}}\!dE\,\frac{d\sigma_j^{pp}}{dE},\qquad
 F_{4,pp}(E_{\min})=\frac{\Sigma_4(E_{\min})}{\Sigma_3(E_{\min})+\Sigma_4(E_{\min})}.
\]
The lower partonic-energy integration boundary $E_{\min}$ is varied between 20 and 40 GeV, with the upper boundary fixed at 50 GeV in Fig.~\ref{hadronic}. Each point therefore represents an integral over a different interval, not the differential fraction at $E=E_{\min}$. For a common luminosity, the integrated ratio $\Sigma_3/\Sigma_4$ is the average of $R_C(E)$ weighted by $d\sigma_4^{pp}/dE$. A common normalization cancels in the fraction, but an energy-dependent change in the spectrum does not. This distinction is particularly relevant to the large absolute-rate uncertainty of semiclassical instanton calculations \cite{KKS,KMS,Mangano,Amoroso}.

We illustrate it at $\sqrt{s}=13$ TeV with sparse samples of the CT18NNLO central-member gluon density \cite{CT18,CT18grid,LHAPDF6}, without claiming official full-grid interpolation. With the partonic kernel fixed, changing from a common inverse-size factorization scale $Q=\langle\mu_R\rangle_{4,c_4}$ to $Q=E$ increases the formal summed weight by a factor of about 23, but changes $F_{4,pp}(20\,\mathrm{GeV})$ by only 1.45--1.84 percentage points. The node-dependent inverse-size insertion of Appendix~\ref{app:numerics}, in which the luminosity weights the collective-coordinate integrand before reoptimizing each temporal saddle, gives similar composition. This insertion is a separate model prescription, not the common-luminosity average above or a derivation of a factorization theorem. In Fig.~\ref{hadronic}(b), the common classical KKS-C transfer of Sec.~\ref{sec:conditional_flavor} and the P2 reference are folded with the same sparse luminosities and KKS tabulated inverse-size scale. Their fractions are close even though their absolute weights differ. These comparisons are not predictions of the ATLAS inclusive or selected cross sections \cite{ATLAS}.

\subsection{Why the low-energy region matters}
The solid curves in Fig.~\ref{hadronic}(a) show the leading node-dependent composition. Raising $E_{\min}$ from 20 to 40 GeV changes the fixed-mass fraction from 0.224 to 0.405 and the running-mass fraction from 0.254 to 0.486. This follows the increasing external fraction at parton level, but only about 1\% of the formal summed 20--50 GeV weight lies between 40 and 50 GeV. Thus, even well-controlled high-energy weights would not determine the integrated composition if the dominant low-energy region were not understood. The dashed and dotted curves illustrate a different effect: multiply the already folded external spectrum by the respective KKS-mean or P2-mean $D_{\rm PS}(E)$ of Sec.~\ref{sec:mass_angular}, leaving the saturated spectrum and saddles unchanged. For $E_{\min}=20$ GeV the P2-mean test reduces $F_{4,pp}$ from 0.224--0.254 to 0.041--0.048, by more than a factor of five. The test isolates kinematic sensitivity and does not supply a matched massive spectrum. The partonic family spread, the PDF scale comparison and this phase-space counterfactual are distinct diagnostics, not components of a physical hadronic uncertainty band.

The lower boundary here is a partonic integration parameter, not a track or calorimeter cut. In particular the ATLAS simulation threshold $E>20$ GeV and its reconstructed track-sum window select different quantities \cite{ATLAS}. No mapping from $E_{\min}$ to that window is assumed. The official PDF uncertainties, physical massive cuts and the experimental migration across energy bins remain necessary for a calibrated prediction.

\section{Testing flavor and event scale}\label{sec:heavy_flavor_measurement}
\subsection{A flavor observable complementary to topology}
The ATLAS search relies on correlations of primary charged tracks to distinguish a candidate isotropic population from soft-QCD backgrounds~\cite{ATLAS}. An independent test of its fermionic interpretation should distinguish primary flavor composition from conventional charm quark production and from changes in topology acceptance. This requires a flavor category measured in the same events as the topology observable, not a comparison to an inclusive charm quark yield alone. For a future physical matched model with spectra $d\sigma_j/dE$ and topology acceptances $A_j(E)$, the selected external fraction is
\begin{equation}
 v=\frac{\int dE\,A_4(E)d\sigma_4/dE}{\sum_{j=3,4}\int dE\,A_j(E)d\sigma_j/dE}.\label{eq:hf_selected_fraction}
\end{equation}
At fixed energy, replacing the physical rates by the conditional weights gives $v=[1+(A_3/A_4)R_C]^{-1}$ as an illustrative relation. At a common stipulated signal fraction $f$, let $q_4,q_3$ and $b$ denote the topology-selected event probabilities for at least one reconstructed charm tag in the two signal classes and background, respectively. A pure external hypothesis $H_4$ and a two-sector mixture $H_{34}$ then give
\begin{align}
 p_4&=(1-f)b+fq_4,\nonumber\\
 p_{34}&=(1-f)b+f[vq_4+(1-v)q_3],\nonumber\\
 p_4-p_{34}&=f(1-v)(q_4-q_3).\label{eq:hf_contrast}
\end{align}
The contrast isolates three ingredients: signal dilution, selected composition and charm-tag separation. Secondary $c\bar c$ production from showers or multiple-parton interactions can make $q_3$ nonzero. The absence of a primary zero-mode charm pair is not the absence of reconstructed charm. Equal selected tag probabilities erase the flavor contrast, and floating the signal fraction or background rate can introduce additional degeneracies. Ordinary charm fragmentation and its dependence on event activity~\cite{ALICE,ALICEMultCharm,ALICEcorr,CMSCharm13} must therefore be controlled in the joint fit rather than interpreted as evidence for an instanton.

\subsection{Soft charm and reconstructed event scale}\label{sec:soft_charm}
Let $H_c$ denote a weakly decaying open-charm hadron carrying charm or anticharm, such as $D^0$, $D^+$, $D_s^+$ or $\Lambda_c^+$ and their antiparticles. Its mass, proper lifetime and transverse momentum are $m_{H_c}$, $\tau_{H_c}$ and $p_{T,H_c}$. For a hadron of fixed momentum, the mean transverse flight distance along its transverse momentum is $\langle L_{xy}\rangle=(p_{T,H_c}/m_{H_c})c\tau_{H_c}$ (here $c$ is the speed of light). Soft charm can thus be studied with displaced daughters and exclusive mass peaks, without requiring a resolved hard charm jet. Representative decay modes are $D^0\to K^-\pi^+$, $D^+\to K^-\pi^+\pi^+$, $D_s^+\to\phi\pi^+$ with $\phi\to K^+K^-$, and $\Lambda_c^+\to pK^-\pi^+$, with charge conjugates included. Inclusive secondary-vertex methods at ATLAS \cite{ATLASSV,ATLASNVSI} motivate a complementary inclusive tag. Measurements of identified charm hadrons~\cite{ALICE,ATLASD,CMSCharm13,LHCbCharm13} establish candidate channels, not efficiencies for the present topology.

For definiteness, let $\mathcal T_{\rm topo}$ be the primary-track collection used to define the event topology. The track scalar transverse-momentum sum is
\[
 S_T=\sum_{i\in\mathcal T_{\rm topo}}p_{T,i}.
\]
In the published ATLAS analysis, the tracks pass Tight Primary, have $p_T>0.5$ GeV and $|\eta|<2.5$, and satisfy $|d_0^{\rm BL}|<1.5$ mm and $|z_0^{\rm PV}\sin\theta|<1.5$ mm; the selected window is $10<S_T<20$ GeV~\cite{ATLAS}. This is a scalar sum over accepted tracks. A charm reconstruction may require a different displaced-track collection. The topology-track selection alone does not establish availability of those daughters. A common event selection with separate primary and displaced collections is preferable to changing the topology definition when a tag is present. Candidate mass sidebands, wrong combinations and displaced-vertex controls are needed to constrain combinatorial background, strange decays, material interactions and charm from beauty decays. None of the cited calibration or ordinary-$pp$ measurements fixes $q_3,q_4$ in the instanton topology.

\begin{figure}[!htbp]
\centering
\includegraphics[width=.98\linewidth]{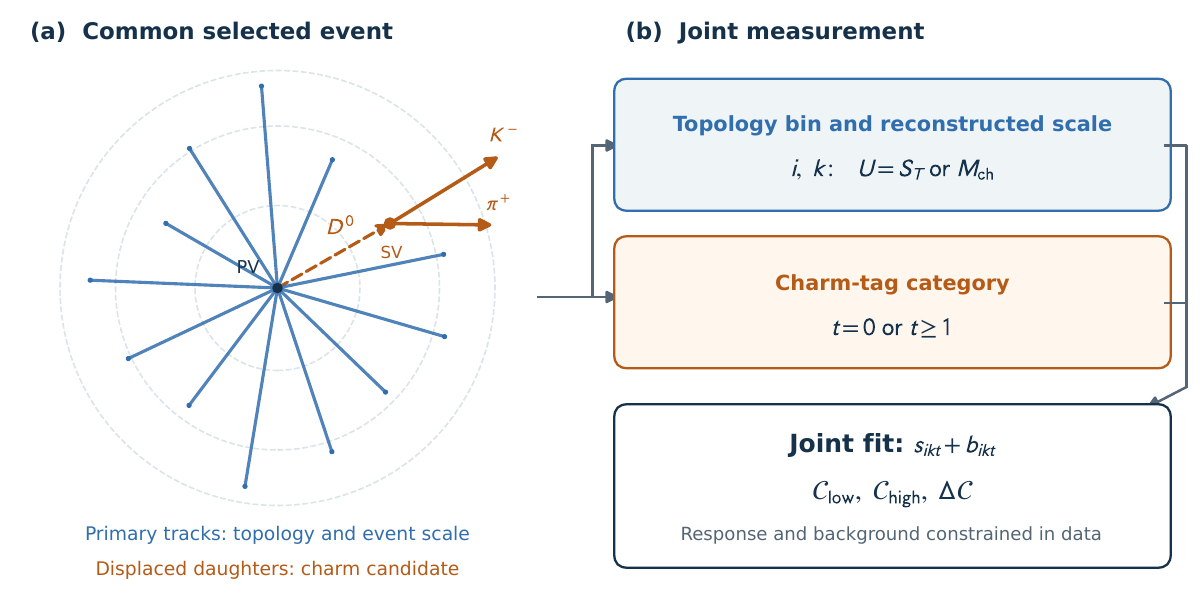}
\caption{Illustration of a joint flavor and event-scale measurement. (a) A transverse view of a hypothetical topology-selected event, with primary tracks from the primary vertex (PV) and a neutral $D^0$ candidate decaying to $K^-\pi^+$ at a secondary vertex (SV). Neither lengths nor track directions are simulated or to scale. (b) The same event contributes to a topology bin $i$, a reconstructed-scale bin $k$ and a charm category $t$, with their joint signal and background yields $s_{ikt}$ and $b_{ikt}$. A joint fit would determine signal charm-tag fractions and their scale contrast; these are not direct measurements of the primary-sector fraction.}
\label{schematic_measurement}
\end{figure}

The proposed experimental distinction is illustrated in Fig.~\ref{schematic_measurement}. Primary tracks define the topology and reconstructed event scale, while displaced charm daughters can define a separate tag in the same event. The two selections must retain their correlations through the joint response. The example $D^0$ decay is only a possible tag; an untagged event is not necessarily an event without a primary charm pair.

\subsection{Flavor-resolved event-scale measurements}\label{sec:mass_proxy}
The energy dependence in Fig.~\ref{flavor}(c) motivates measuring the charm-tag fraction in bins of a reconstructed event-scale proxy $U$. Examples are $U=S_T$ or the charged-track invariant mass $U=M_{\rm ch}$, where $M_{\rm ch}^2=(\sum_{i\in\mathcal T_{\rm topo}}p_i)^2$ uses a fixed mass assignment (for example the charged-pion mass) for all tracks. Charged-particle invariant mass and event shapes have already been measured in minimum-bias $pp$ data by CMS \cite{CMSMinBiasShapes}. Neither proxy equals $E$; neutral particles, acceptance, radiation, hadronization, MPI and migrations affect the mapping. The mass of an individual charm candidate identifies the hadron, not the transition energy. Correlations arising when a charm daughter also enters $\mathcal T_{\rm topo}$ must be included in the response or tested with a separately defined activity estimator \cite{ALICEcorr,ALICEMultCharm}.

Let $i$ index mutually exclusive topology bins, $k$ bins of $U$, and $t$ reconstructed tag categories, with $t=0$ denoting no tag and $t\ge1$ at least one tag, not the true number of primary charm quarks. For integrated luminosity $\mathcal L_{\rm int}$, a joint response $\mathcal R_{j,ikt}(E)$ including trigger, reconstruction, selection and bin migrations gives the expected signal yield
\begin{equation}
 s_{ikt}=\mathcal L_{\rm int}\sum_j\int dE\,\frac{d\sigma_j}{dE}\,\mathcal R_{j,ikt}(E).\label{eq:joint_response}
\end{equation}
The signal charm-tag fraction in bin $k$ and the difference between high-proxy and low-proxy regions are
\begin{equation}
 \mathcal C_k=\frac{\sum_i\sum_{t\ge1}s_{ikt}}{\sum_i\sum_t s_{ikt}},\qquad \Delta\mathcal C=\mathcal C_{\rm high}-\mathcal C_{\rm low}.\label{eq:charm_proxy}
\end{equation}
Let $\mathcal B_{\rm low}$ and $\mathcal B_{\rm high}$ be disjoint sets of reconstructed bins covering a low-$U$ and a high-$U$ region, respectively. Explicitly, for $B={\rm low,high}$,
\[
 \mathcal C_B=\frac{\sum_{k\in\mathcal B_B}\sum_i\sum_{t\ge1}s_{ikt}}{\sum_{k\in\mathcal B_B}\sum_i\sum_ts_{ikt}}.
\]
Thus, these are signal-yield-weighted fractions in each region, not unweighted averages of $\mathcal C_k$. Their boundaries should be fixed within the accepted reconstructed range after a response and background study. No numerical split or equality with low/high partonic $E$ is assumed here. These are fitted signal fractions, not raw data tag rates or uncorrected estimates of $F_4$. The common signal normalization cancels, but the correlated acceptance and flavor response do not. In particular, the sign of $\Delta\mathcal C$ cannot be inferred from leading $F_4(E)$ alone. A joint likelihood in topology, $U$ and charm categories, with background and charm mass sidebands, would test the flavor and mass-spectrum aspects of the ATLAS motivation. Since $S_T$ enters the original classifier, its correlations with the discriminants and any ABCD control-to-signal transfer must be reevaluated, not treated as independent information by construction~\cite{ATLAS}.

\subsection{When can flavor discriminate?}\label{sec:frontier}
\begin{figure}[!htbp]
\centering
\includegraphics[width=.98\linewidth]{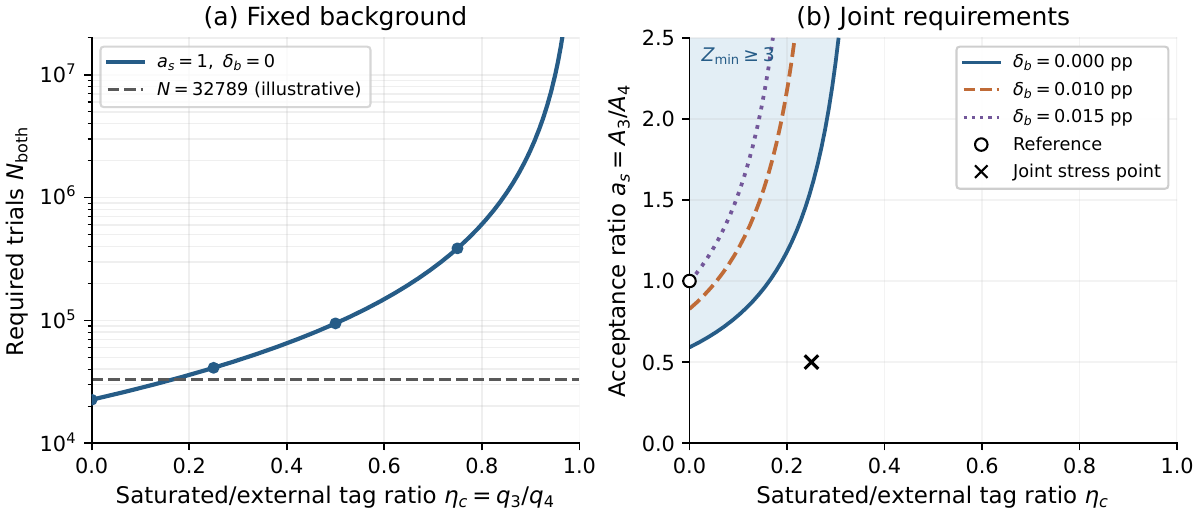}
\caption{Illustrative flavor-identifiability conditions at the 30 GeV fixed-mass reference. (a) Required independent trials for both directional expected likelihood indices to reach 3 at $a_s=1$ and fixed background; the horizontal line is the stipulated $N=32789$. (b) Minimum acceptance ratio $a_s=A_3/A_4$ as a function of response ratio $\eta_c=q_3/q_4$, for $N=32789$ and three background-probability half-widths $\delta_b$ (pp denotes percentage points). The shaded region corresponds to $Z_{\min}\ge3$ for $\delta_b=0$; for nonzero widths the allowed region is above the respective boundary. The reference and joint stress point are defined in Appendix~\ref{app:measurement}. This is a counting contract, not an experimental sensitivity forecast.}
\label{frontier}
\end{figure}

Equation~\eqref{eq:hf_contrast} shows why more events alone are not enough. Figure~\ref{frontier} illustrates the interplay at 30 GeV for fixed mass ($R_C=2.533$), a nominal signal fraction $f=0.120443$ inspired by the ATLAS fit~\cite{ATLAS}, and stipulated probabilities $q_4=0.0178703$, $b=0.005$. With equal acceptances and $q_3=0$, the mixture is nearly degenerate with background ($p_{34}-b\simeq7\times10^{-6}$). Panel (a) shows the required independent trial count $N_{\rm both}$ for a two-direction expected likelihood index of 3, increasing as the ratio $\eta_c=q_3/q_4$ approaches unity. At $q_3=b$, the requirement is about $4.47\times10^4$ trials, above the stipulated $32789$. Panel (b) shows how changing the relative topology acceptance $a_s=A_3/A_4$ alters this requirement at fixed trial count: larger $a_s$ or smaller $\eta_c$ improves separation in this contract, and a wider absolute background-probability interval $\delta_b$ shrinks the allowed region. The shaded region corresponds to fixed background. Appendix~\ref{app:measurement} defines the index from the expected log-likelihood ratios in the two directions, the background intervals, and the exact binomial test used to illustrate counting power. The Kullback--Leibler (KL) chain rule discussed there relates the information in a binary tag to that in a joint tag and event-scale measurement for fixed hypotheses. The example is a design limitation, not a calibrated ATLAS sensitivity or an assertion about the number of independent trials in its actual fit. Matching both physical sectors and validating their hadronization and control-to-signal response remain necessary; generator documentation \cite{Sherpa3} does not establish those inputs.

\FloatBarrier
\subsection{Independent tests at other LHC experiments}\label{sec:other_experiments}
A test of the fermionic structure of a candidate instanton contribution need not be specific to ATLAS. CMS has a particularly relevant central-detector opportunity: the 2018 special-run measurement of event shapes at 13 TeV uses about seven million randomly triggered events, corresponding to $64\,\mu\mathrm b^{-1}$, with approximately one inelastic collision per crossing \cite{CMSMinBiasShapes}. Its detector-level topology selection uses a single reconstructed primary vertex and associated tracks with $p_T>0.5$ GeV and $|\eta|<2.4$. The measured charged tracks invariant mass and isotropy, including their multiplicity dependence, provide a starting point for an independent topology study. All tested generator setups predict less isotropic events than observed. CMS explicitly does not interpret this discrepancy as instanton production. The discrepancy instead emphasizes the need to constrain ordinary soft-QCD backgrounds before attributing an isotropic component to a particular mechanism. The published unfolded observables contain no charm category and cannot by themselves realize Eq.~\eqref{eq:joint_response}.

CMS reconstructs prompt $D^0$, $D^+$ and $D^{*+}$ mesons in a separate 2016 data sample at 13 TeV, with $4<p_T<100$ GeV and $|\eta|<2.1$~\cite{CMSCharm13}. Its high-multiplicity measurements also demonstrate prompt $D^0$ azimuthal correlations, including in the range $2<p_T<6$ GeV~\cite{CMSCharmFlow}. The independent minimum-bias charged-particle spectra \cite{CMSMinBiasSpectra} provide further ordinary-QCD reference distributions. These results do not establish a soft-charm efficiency in the 2018 topology sample. A joint measurement would first require access to the necessary displaced-track and particle information in a common low-threshold stream, together with its trigger, prompt/nonprompt charm separation and topology-dependent response. A high-threshold charm or jet trigger cannot simply be substituted for this event selection \cite{KMS,Amoroso}.

ALICE offers a complementary route through low-momentum identified charm at midrapidity. Its prompt-charm measurements at 13 TeV extend the $\Lambda_c^+$ spectrum to $p_T=0$~\cite{ALICE}. This is a hadron-level spectrum, not a zero-threshold efficiency for each decay daughter. Measurements of light-flavor production versus transverse spherocity~\cite{ALICESpherocity} and of the multiplicity dependence of charm baryon-to-meson ratios~\cite{ALICEMultCharm} show both the potential and the challenge of a charm--topology analysis. In particular, the changing $\Lambda_c^+/D^0$ ratio requires control of species-dependent fragmentation and reconstruction as functions of activity. These studies motivate a measurement with a common $pp$ event selection and a separate activity estimator where feasible, not the multiplication of independent published spectra. The high-multiplicity spherocity selection need not retain the same low-mass transition population as the ATLAS selection.

LHCb provides a complementary forward measurement rather than a reproduction of central event isotropy. Its prompt $D^0,D^+,D_s^+,D^{*+}$ spectra at 13 TeV cover $0<p_T<15$ GeV and $2<y<4.5$ \cite{LHCbCharm13}. These are the quoted overall measurement ranges, not a common efficiency plateau for all species. Forward prompt charged-particle production has also been measured at 13 TeV down to $p_T=80$ MeV in $2\le\eta<4.8$ \cite{LHCbCharged13}, complementing the earlier 7 TeV forward multiplicity measurements \cite{LHCbMultiplicity}. A charm tag versus forward activity or local charged mass is therefore a natural complementary observable. Quantitative predictions require the transition-rapidity spectrum and the correlated charged and charm response, neither of which follows from the energy-only weights here. Rapidity-gap or proton-tagged production \cite{Diff,CentralGK,Forward} would constitute separate initial-state and selection hypotheses; no inclusive-to-diffractive rate transfer is implied.

For all three experiments, the decisive comparison is a joint, fiducial flavor and event-scale distribution with a topology-sensitive background control, not an inclusive charm cross section. In a future matched model, one could generalize Eq.~\eqref{eq:joint_response} to include the transition rapidity $Y$ and an experiment index $d$, with spectra $d^2\sigma_j/(dE\,dY)$ and detector-specific responses $\mathcal R^{(d)}_{j,ikt}(E,Y)$, understood as conditional on a specified hadronization and radiation model. A combined likelihood could then share the physical production parameters while profiling experiment-specific backgrounds and response uncertainties (and any genuinely shared nuisance parameters). Different fiducial charm fractions are expected in general. No such matched spectra, common-event response or joint data likelihood are provided by the cited measurements, so neither an experiment ranking by sensitivity nor an independent instanton signal is inferred.

\section{Conclusions}\label{sec:conclusions}
An isotropic hadronic final state probes the collective character of a possible QCD instanton transition, but does not by itself identify its fermionic structure. Charm quark is particularly informative in this respect: the charm zero mode can be saturated either by an external pair or by the quark mass. In the stipulated four-active-flavor kernel, the mass-insertion weight remains competitive even at partonic energies well above the charm quark threshold. This is a statement about the modeled weight competition, not a determination of a physical charm-production probability. The external-charm fraction of the two leading weights increases from 18--20\% at 20 GeV to 46--55\% at 50 GeV in the reference prescriptions. The competition is governed by the size and overlap of the fermionic modes and by the collective-coordinate measure, rather than by $E/m_c$ alone. The sensitivity of the relative ordering to the fermionic color-orientation model and of the hadronic composition to the low-energy region identifies finite-mass dynamics as central to the interpretation of this fraction.

A second consequence of mass saturation is that changing the primary fermion content changes the configurations that contribute to the transition. In the reference kernel, the saturated structure has a smaller interaction insertion at the common external-sector temporal saddle, yet a larger insertion at its own saddle. This distinction explains why the formal parton-count deficit can be much smaller than the loss of two primary quarks might suggest. However, the much larger deficit obtained with the size-dependent amplitude estimate shows that this compensation cannot be identified with a physical gluon multiplicity on the basis of the semiclassical interaction response alone. Thus, multiplicity and isotropy, though valuable for selecting a candidate population, do not determine its primary flavor content. Establishing physical massive cuts and a multiplicity law with a justified integration cycle remains necessary before either sector can be assigned a predictive hadronic event rate.

These observations motivate a flavor-resolved measurement of the candidate population rather than an absolute-rate interpretation of the ATLAS excess. Correlating soft open-charm tags with topology and reconstructed event scale could test the flavor dependence of a matched instanton hypothesis. A calibrated common-event response and conventional charm controls would be needed to assess whether primary charm can be distinguished from secondary production and selection effects. Complementary central and forward measurements at other LHC experiments could probe the same physical hypothesis in different fiducial regions. The present results provide a theoretical rationale for such measurements, not a calibrated sensitivity or evidence for a particular physical charm fraction. Ultimately, establishing the instanton interpretation requires consistency of the collective hadronic signature with its characteristic fermionic structure.

\section*{Acknowledgments}
We thank Lei Wu and Hui Wang for helpful discussions. The author is supported by the National Natural Science Foundation of China (NNSFC) under grants No.~12335005, No.~12575118, and the Special funds for postdoctoral overseas recruitment, Ministry of Education of China.

\section*{AI Use Disclosure}
OpenAI ChatGPT (GPT-6.2) was used under the author's direction to assist with theoretical analysis and reasoning, analytical derivations, code development, numerical computations and cross-checks, literature synthesis, visualization of numerical results, and manuscript preparation.

The authors established the research objectives, physical framework, and computational methodology. All AI-assisted scientific content was critically reviewed and verified by the authors through independent analytical derivations, numerical recalculations, and examination of the relevant literature, as appropriate. The authors determined the final scientific conclusions and take full responsibility for the work and the final manuscript.

\appendix
\section{Fermionic and semiclassical ingredients}\label{app:theory}
We specify the projected fermionic approximation and semiclassical measure; their numerical implications are discussed in the Appendix~\ref{app:numerics}.

\subsection{Fermionic projection and mass dependence} The paired nonzero eigenvalues of $\not D_E$ give $\det{}'M=\prod_{\lambda_n>0}(m^2+\lambda_n^2)$ in a finite regulator. Equation~\eqref{eq:source} follows by expanding the rank-one zero-mode source bilinear. The coefficient of one source pair is $\det{}'M(P_0+mS_{\rm NZ})$. An interacting $I\bar I$ pair has zero net index, so the isolated chiral zero modes do not need to remain exact eigenmodes of zero eigenvalue. Let $A_{\rm val}\equiv A_{\rm val,\mu}^{a}(x;\rho,\bar\rho,R,\Omega)T^a$ denote the Euclidean gauge potential of the instanton--anti-instanton valley, with $T^a$ fundamental color generators and $\Omega$ the relative orientation. It is distinct from the coupling variable $A=4\pi/\alpha_s$. With common renormalization, the charm quark generating functional reads
\begin{equation}
 Z_c=\left[\frac{\det M_c}{\det(\not\partial_E+m_c)}\right]_{\rm ren}e^{\bar\eta M_c^{-1}\eta},\qquad M_c=\not D_E[A_{\rm val}]+m_c.
\end{equation}
Source coefficients require both the determinant and propagator in that field. They are not physical cuts without continuation and LSZ matching \cite{GuidaKonishi,GuidaMagnoli}. On the orthonormal isolated-mode subspace $P$ spanned by opposite-chirality modes, the projected block is $B=\left(\begin{smallmatrix}m_c&T\\-T^*&m_c\end{smallmatrix}\right)$, $T=\langle\psi_I|\not D_E[A_{\rm val}]|\psi_{\bar I}\rangle$ (mass dimension one). Hence, $\det B=m_c^2+|T|^2$. This is not a sum of exclusive cross sections. Writing $M_c=\left(\begin{smallmatrix}B&C\\D&F\end{smallmatrix}\right)$ on $P\oplus(1-P)$, block elimination gives the exact regulated relations
\begin{equation}
 \det M_c=\det F\det(B-CF^{-1}D),\qquad (PM_c^{-1}P)|_P=(B-CF^{-1}D)^{-1}.
\end{equation}
A sufficient small-mixing criterion for expanding the projected inverse and determinant is $\|B^{-1}CF^{-1}D\|\ll1$. A small ratio $m_c/E$ alone does not establish this hierarchy. For $\omega\ne0$, define the dimensionless matching coefficient $C_T\equiv T\sqrt{\rho\bar\rho}/\omega$. The projected mass-to-overlap ratio is $m_c^2\rho\bar\rho/(|C_T|^2\omega^2)$. Neither the phase nor magnitude of $C_T$ follows from determinant algebra. Equation~\eqref{eq:weights} uses a stipulated leading cut prescription rather than a computation of $C_T$ or the full interacting determinant. In particular, isolated-background determinants \cite{DHLMshort,DHLM} do not fix the interacting one.

Separation provides an independent mass scale. For illustration, in a free Euclidean theory with mass $m$ and separation length $R=\sqrt{R_\mu R^\mu}$, the scalar propagator is $\Delta_m(R)=mK_1(mR)/(4\pi^2R)$. Here $K_\nu$ is the modified Bessel function of the second kind of order $\nu$ (not the fermionic factor $\mathcal K_j$ or the phase-space ratio $K_N$). Using $\partial_R\Delta_m=-m^2K_2(mR)/(4\pi^2R)$, the free connected chiral-current contraction in the normalization used here is $W_m=2[\partial_R\Delta_m]^2$ per color. Relative to its massless limit, this gives $W_m/W_{m=0}=[x^2K_2(x)/2]^2$, where $x=mR$. This illustrates the independent scale $mR$, not a correction to the valley kernel.

For the mass insertion itself, the unequal-size alternatives multiply $\mathcal K_3$ by $\cosh^{2\lambda}(a/2)$, $\lambda=-1,0,+1$, corresponding to the squares of the harmonic, geometric and arithmetic means of the two instanton sizes, respectively. These prescriptions coincide at equal sizes, but do not constitute independently derived massive kernels. The one-loop mass exponent in Eq.~\eqref{eq:rg} is $\gamma_0/(2\beta_0)=12/25$ with $\gamma_0=8$ in the convention $d\ln m/d\ln\mu=-\gamma_0\alpha_s/(4\pi)$. Decoupling and higher-order density matching are not included \cite{BW,CKS}.

With four active flavors and $A=4\pi/\alpha_s$, the two-loop running equations are
\begin{equation}
 \frac{dA}{d\ln\mu}=2\beta_0+2\beta_1/A,\qquad \frac{d\ln m}{d\ln\mu}=-\gamma_0/A-\gamma_1/A^2,
\end{equation}
where $\beta_1=102-38N_f/3$, $\gamma_1=404/3-40N_f/9$ \cite{ChetyrkinMass,CKS}. We use the same $A(1\,\mathrm{GeV})$ and $m(m_0)$ and evaluate $A$ consistently in the action, hard term and leading density power. The leading density is retained without two-loop matching or decoupling.

\subsection{Collective-coordinate measure and color orientation}
The most attractive valley action is \cite{KMS}
\begin{align}
 \mathcal S(z)&=3\frac{6z^2-14}{(z-z^{-1})^2}-17\nonumber\\
 &\quad-3\ln z\left[\frac{(z-5z^{-1})(z+z^{-1})^2}{(z-z^{-1})^3}-1\right].\label{eq:valley}
\end{align}
The real limits are $\mathcal S(1)=0$, $1-\mathcal S\sim6/z^2$, and $\omega(1)=3\pi/8$, $\omega\sim4z^{-3/2}$. The density without the classical exponential is $\kappa\rho^{-5}(A/2)^6(\rho\mu_R)^{\beta_0}$. Two densities and four external gluon residues supply $(A/2)^{14}$ in the KMS normalization, with prefactor $\kappa^2\pi^4/(36\cdot4)$. The residues supply $(\rho^2 E)^2(\bar\rho^2 E)^2$. The hard term is $H=\alpha_s(\rho^2+\bar\rho^2)E^2\ln(E^2/\mu_R^2)/(16\pi)$, which reduces to the expression in Sec.~\ref{sec:restricted_framework}. The orientation ansatz has seven Gaussian directions and one stabilizer, giving $3^{7/2}(AV)^{-7/2}/(9\sqrt\pi)$ multiplying $e^{-A\mathcal S}$ \cite{KMS}. At $AV\to0$, this approximation is nonuniform. Using $d\rho\,d\bar\rho/(\rho\bar\rho)=da\,db_y/2$, $d^4R=4\pi E^{-4}dr_0\,r^2dr$ and $(\mu_R^2\rho\bar\rho)^{\beta_0}=1$ gives Eq.~\eqref{eq:G}, including $C_{\rm inst}=\kappa^2\pi^4\sqrt{\pi/3}/2^{17}$ with $\kappa=0.0025e^{0.291746N_f}$. The KMS normalization is inherited, not a new all-orders LSZ derivation.

For the local Gaussian normalization, in the six-coordinate measure of Sec.~\ref{sec:local_gaussian}, $d\rho\,d\bar\rho/(\rho\bar\rho)=da\,db/2$. The density and initial-state factors yield $A^{14}$, giving $C=\kappa^2\pi^4/(288\cdot2^{14})$ before the spatial angular integration. At the symmetric saddle ($a=0$, $\boldsymbol r=0$), let $y=e^b=E^2\rho\bar\rho$ and $\Psi_\zeta$ denote the derivative of the stationary exponent through $\zeta$ at fixed $b$, excluding the explicit terms $c$ and $-H$. The block $D_{cb}$ is defined in Sec.~\ref{sec:local_gaussian}. Since $\zeta=2\cosh a+(c^2+\boldsymbol r^2)/y$, differentiation gives the following curvatures for the geometric insertion:
\begin{align}
 M_{r_ir_i}&=2\Psi_\zeta/y,& M_{aa}&=2\Psi_\zeta-H,\nonumber\\
 0&=1+2c\Psi_\zeta/y,& h_r&=1/c,\quad h_a=yh_r+H.
 \label{eq:curvature_checks}
\end{align}
The $cb$ block has one positive and one negative real eigenvalue. The other four eigenvalues are negative, giving Eq.~\eqref{eq:full_gauss_bridge} as the local Gaussian magnitude. For the equal-size variables $u_\rho=E\rho$ and $\chi=R/\rho$ at the spatially symmetric saddle, $c=u_\rho\chi$ and $b=2\ln u_\rho$. The absolute Jacobian is 2 and $\det M_{u_\rho,\chi}=4D_{cb}$ at the saddle. Thus, the reduced-to-full bridge is unchanged by this constant measure factor.

The alternative gauge anchor is four-flavor one-loop running with $\alpha_s(M_Z)=0.119$; the running insertion-mass definition remains that of Eq.~\eqref{eq:rg}. The angular Gaussian factors used here are
\begin{align}
 \mathcal O_{\rm KKS}&=\frac{3\sqrt3}{\pi^4}\left(\frac{\as}{2\zeta\mathcal S_\zeta}\right)^{7/2},\nonumber\\
 \mathcal O_{\rm KMS}&=\frac{1}{9\sqrt\pi}\left(\frac{3}{X}\right)^{7/2}.
\end{align}
Here $\mathcal S_\zeta=d\mathcal S(z(\zeta))/d\zeta$. The first angular factor follows from Eq.~(47) of Ref.~\cite{KMS} on equal sizes. Away from equal sizes, we adopt $\chi_{\rm eff}^2=\zeta-2$, an invariant continuation rather than a derived unequal-size angular determinant. 
The latter's factorized angular interaction is $X f(O)$, with $f(O)=[2|\operatorname{tr}O|^2-\operatorname{tr}(OO^\dagger)]/6$ for the upper-left $2\times2$ block $O$ of the relative orientation. For numerical Haar generation, we use the QR construction~\cite{Mezzadri}. The normalized Haar average $J(X)=\int d\Omega\,\exp[Xf(O)]$ is unchanged on replacing $SU(3)$ by $U(3)$ since $f$ is overall-phase invariant. 

The singular values of $O$ are $1,\sqrt w$ with $w=|U_{33}|^2$ distributed as $2(1-w)$. Bi-unitary invariance gives $|\operatorname{tr}O|^2=s(1+w+2\sqrt w\cos\theta)$, where $s$ is uniform on $[0,1]$ and $\theta$ is uniform in phase; $\operatorname{tr}(OO^\dagger)=1+w$. Integrating the phase yields
\begin{equation}
 J(X)=2\int_0^1 dw\,(1-w)\int_0^1 ds\,
 e^{X(2s-1)(1+w)/6} I_0(2Xs\sqrt w/3),
 \label{eq:haar_test}
\end{equation}
where $I_0$ is the modified Bessel function. The prefactor is $\mathcal O_{\rm Haar}=J(X)e^{-X}$, with $J(0)=1$. This angular ansatz neglects fermionic orientation dependence; finiteness at $X=0$ does not fix the physical contour. 

The Gaussian coefficient can be recovered directly from the Haar measure. Write $U=\exp(i\theta_a\lambda_a/2)$ using $\operatorname{tr}\lambda_a\lambda_b=2\delta_{ab}$. Expansion of $f$ about the identity gives $f=1-\sum_{1}^{3}\theta_a^2/3-\sum_{4}^{7}\theta_a^2/8+O(\theta^3)$; $\lambda_8$ generates the stabilizer. The angular Hessian therefore has three eigenvalues $-2/3$, four $-1/4$ and one zero in this convention. In Eq.~\eqref{eq:haar_test} before phase integration, set $w=1-\epsilon$, $s=1-\nu$, $\theta\simeq0$. Then, $f\simeq1-\epsilon/2-4\nu/3-\theta^2/3$; normalized Haar measure is $2\epsilon\,d\epsilon\,d\nu\,d\theta/(2\pi)$. The three Laplace integrals give $J(X)e^{-X}\sim(3\sqrt3/\sqrt\pi)X^{-7/2}$, independently reproducing the KMS coefficient. 

For a fermionic orientation diagnostic, use $J_j(X)=\langle h^j e^{Xf}\rangle$, $h=|\operatorname{tr}O|^2/4$; $h=1$ at maximal attraction, but is not constant away from it. In the positive-mode integral replace the angular exponential by $J_j(\xi X)$. We denote an $N$-point Gauss--Legendre quadrature in each integration variable by GL$N$. GL36/48 compares 36 and 48 nodes per variable in the three-dimensional angular integral. Their values of $\ln J_j$ differ by at most $4.2\times10^{-8}$ on the sampled grid. This extrapolation is a sensitivity diagnostic, not a physical angular-fermionic determinant. The factorized Haar effective exponent $p_{\rm eff}=X[1-(\ln J)\prime(X)]$ is 3.375, 3.727 and 3.516 at $X=5,8,100$, respectively. The direct integral tests finite-$X$ angular averaging, not variations of the underlying bosonic $f(O)$.

The projected fermionic block makes the origin of the preceding $h^j$ weights explicit. On the real Euclidean domain, let $\mu_f=m_f\sqrt{\rho\bar\rho}$ and stipulate $t=\omega\operatorname{tr}O/2$ in the dimensionless projected block $B_f=\left(\begin{smallmatrix}\mu_f&t\\-t^*&\mu_f\end{smallmatrix}\right)$. Three massless flavors and one massive charm give the exact determinant of the specified eight-dimensional block,
\begin{equation}
 \det B_8=(\omega^2h)^3(\mu_c^2+\omega^2h)=\mathcal K_3h^3+\mathcal K_4h^4.\label{eq:projected_angular}
\end{equation}
This is a polynomial identity of the ansatz, not a derivation of two cut weights. The matching coefficient in the dimensionful overlap and the nonzero-mode determinant and Schur complement discussed above are not fixed by the scalar action or this block. In particular, the background field at arbitrary orientation, its regulated massive spectrum and amputated source correlation functions are required. The matrix identity can be checked directly without making an assumption about a massive cut. Numerical checks of the block algebra are supplied in the companion archive.

Using the Haar variables of Eq.~\eqref{eq:haar_test}, expansion of the phase average and integration over $s,w$ yield
\begin{equation}
 J_j(0)=\langle h^j\rangle=\frac{1}{4^j(j+1)}\sum_{k=0}^j\binom jk^2\frac{2}{(k+1)(k+2)}.
\end{equation}
Thus, $J_3(0)=7/320$ and $J_4(0)=7/640$. These moments normalize the angular quadrature. The ratio is 2 at $X=0$ and tends to 1 as $X\to+\infty$, where the normalized measure concentrates at $h=1$. These are limits of the stipulated projected model, not bounds on integrated physical flavor weights.

\subsection{Fugacity response and asymptotics}
For a fully stationary local exponent $\Phi_j(x,\xi)$, $x=(c,b,a,\boldsymbol r)$, with Hessian $M_j$, the derivative of Eq.~\eqref{eq:full_gauss_bridge} contains the saddle response $\dot x=-M_j^{-1}\nabla_x\partial_\xi\Phi_j$ and $\mathcal M_j=\partial_\xi\Phi_j-\frac12\operatorname{tr}(M_j^{-1}\dot M_j)$. Any factors kept outside the stationary exponent contribute their total derivative along $x(\xi)$ in addition. In G0--G2, the derivative acts on the complete weight, including the nonstationary factors where present. The remaining temporal derivative is given in Appendix~\ref{app:numerics}. Neither response defines a validated physical gluon probability-generating function.

At fixed real temporal coordinate, the radial integrands behave as $r^{-8}$ and $r^{-2}$ for $I_4$ and $I_3$, respectively. Their integrals converge but the latter's first separation moment need not. The literal unrestricted size integral is also problematic: at fixed $0<e^{b_y}<1$, the hard factor grows exponentially with size asymmetry. These features motivate restricted domains and the separate continuation test. They do not demonstrate a divergence of physical QCD.

\section{Numerical definition and essential sensitivity checks}\label{app:numerics}
We specify the restricted integrals and distinguish quadrature error from sensitivity to the physical ansatz. Detailed convergence records and implementations are provided in the numerical archive.

\subsection{Reference integrals and massive phase space}
The D4 region of Eq.~\eqref{eq:D4} is symmetric under $a\to-a$. For $L=\ln(E/\mathrm{GeV})$, its positive half can be parametrized by $a=Lu$, $b_y=a+2(L-a)v$ and $r=\lambda_r w/(1-w)$, with $u,v,w\in[0,1]$ and positive radial map scale $\lambda_r$. Including the negative half gives $2\,da\,db_y\,dr=4L(L-a)\lambda_r(1-w)^{-2}du\,dv\,dw$ before the radial factor $r^2$. As in Appendix~\ref{app:theory}, GL$N$ denotes $N$ Gauss--Legendre nodes per integration coordinate. Here, the coordinates are $a,b_y,r$. Mixed rules specify the three orders separately, and the temporal integral has its own quadrature. The integrals are summed logarithmically and the real temporal stationary point is required to have positive curvature. The D1 reference differs from D4 by its size constraints $b_y\ge0$, $|a|\le8$, $\alpha_s(\mu_R)\le0.6$, with $r\ge0$.

The reference GL40/56 comparisons at the two endpoints (20 GeV running mass and 50 GeV fixed mass) differ by less than $1.3\times10^{-5}$, relatively. The real-saddle reference values are collected in Table~\ref{tab:baseline}. As a normalization comparison, the D1 external-sector weights at 50, 100 and 150 GeV are $207504$, $1292.13$ and $53.14$ pb, respectively, within $0.17\%$ of the KMS values $207330$, $1290$ and $53.1$ pb. The latter two energies are normalization checks, not additional flavor benchmarks. Reproducing the normalization does not establish the multiplicity interpretation of the interaction insertion.

\begin{table}[tbp]\centering\small
\caption{Geometric D4 reference weights, rounded from the seven-energy GL40 replay. The external moment is common to fixed and running mass. $\Delta n_g$ is evaluated at the separate real saddles.}\label{tab:baseline}
\begin{tabular}{rrrrrrr}\toprule
$E$ (GeV)&$R_C$ fixed&$R_C$ run&$F_4$ fixed&$F_4$ run&$\Delta n_g$ fixed&$\Delta n_g$ run\\\midrule
20&4.5036&4.0556&0.1817&0.1978&1.557&1.609\\
30&2.5332&2.0244&0.2830&0.3306&1.551&1.599\\
40&1.6631&1.2286&0.3755&0.4487&1.548&1.593\\
50&1.1922&0.8312&0.4562&0.5461&1.546&1.589\\
\bottomrule\end{tabular}\end{table}

For the equal-size classical reference, write $u_\rho=E\rho$, $A_\rho=4\pi/\alpha_s(1/\rho)$ and $\chi=R/\rho$. In the KKS equal-size classical saddle, $\mathcal S_\chi\equiv\mathcal S(z(\chi))$ and $\mathcal S_\chi'=d\mathcal S_\chi/d\chi$; stationarity gives $u_\rho/A_\rho=\mathcal S_\chi'$ and
\begin{equation}
 \chi=\frac{u_\rho}{A_\rho}(2\ln u_\rho+1)+\frac{2\beta_0u_\rho\ln u_\rho}{A_\rho^2}-\frac{2\beta_0\mathcal S_\chi}{u_\rho},\quad \ln z=2\operatorname{arsinh}(\chi/2).
\end{equation}
The reconstruction uses four-flavor one-loop running with $\alpha_s(M_Z)=0.119$ (a separate inferred anchor, not a replacement for Eq.~\eqref{eq:rg}). Its classical gluon mean $\mu=u_\rho^2\ln u_\rho/(2A_\rho)$ is 5.469, 6.038, 6.441 and 6.753 at the four primary energies. For $N=8+n$ labeled partons, cluster the two charm momenta into $P_c=p_c+p_{\bar c}$ and the remaining $N-2$ massless partons into $P_X=\sum_{i\ne c,\bar c}p_i$. Their invariant masses squared are $s_c=P_c^2$ and $s_X=P_X^2$ (Minkowski metric, $p^2=m^2$). With $x=s_c/E^2$, $y=s_X/E^2$ and $x_m=4m_0^2/E^2$, the factorization $d\Phi_N=ds_c\,ds_X\,\Phi_2(E;\sqrt{s_c},\sqrt{s_X})\Phi_2(\sqrt{s_c};m_0,m_0)\Phi_{N-2}^{(0)}(\sqrt{s_X})/(2\pi)^2$ and $\Phi_N^{(0)}=E^{2N-4}/[2(4\pi)^{2N-3}\Gamma(N)\Gamma(N-1)]$ give
\begin{align}
 K_N={}&(N-1)(N-2)^2(N-3)\int_{x_m}^1 dx\int_0^{(1-\sqrt x)^2}dy\,y^{N-4}\nonumber\\
 &\times\sqrt{\lambda(1,x,y)}\sqrt{1-x_m/x},\qquad \lambda(a,b,c)=(a-b-c)^2-4bc,\\
 D_{\rm PS}(E)&=\sum_{n=0}^{60}e^{-\mu}\frac{\mu^n}{n!}K_{8+n}.
\end{align}
Here $\Phi_2=\sqrt{\lambda(s,m_1^2,m_2^2)}/(8\pi s)$. The ratio is normalized to massless phase space, $0\le K_N\le1$, and the omitted Poisson weight is below $7\times10^{-26}$ for both means. The GL120/200 values agree at the displayed precision. The P2 mean is taken from the fixed-coordinate external moment and the test mass remains $m_0$ for both insertion choices. The Poisson law and fixed test mass are assumptions of this independent kinematic diagnostic, not matched massive dynamics.

\subsection{Saddle-point and fluctuation dependence}
The classical reference exponent is $\mathcal F=u_\rho\chi-A\mathcal S-u_\rho^2\ln u_\rho/A$~\cite{KKS}. The reduced G1 prescription in Sec.~\ref{sec:conditional_flavor} varies the sector-dependent fermionic exponent while retaining only the coupled temporal--size fluctuation factor. The completed prescription includes the remaining factors in Eq.~\eqref{eq:ratio_bridge}. For the published KKS hybrid curvatures, $h_r=(u_\rho\chi)^{-1}$, $h_a=u_\rho(4+\chi^2)/(4\chi)+u_\rho^2\ln u_\rho/(2A)$ and $|D_{cb}|=[1-2\mathcal S''(\chi)\ln u_\rho]/4$. The size-asymmetry curvature uses the published fixed-arithmetic-mean convention. These blocks reproduce the prefactor of Eq.~(54) in~\cite{KKS}. A direct RG Hessian is a different approximation. The stationary calculation reproduces the five published production knots used in the fold within $0.51\%$ at their printed energies. The fold uses the published values without extrapolation across heavy-flavor thresholds.

The factorized comparison spans the two gauge anchors, three angular prescriptions, and three local saddle organizations G0--G2, together with the positive-mode-integrated alternatives. At each energy and for each insertion-mass prescription, define $R_{\max}=\max_{p\in\mathcal P}R_C^{(p)}$ and $R_{\min}=\min_{p\in\mathcal P}R_C^{(p)}$, where $\mathcal P$ is this factorized family (excluding the projected fermionic angular model and the phase-space counterfactual). The relative spread $100(R_{\max}/R_{\min}-1)\%$ reaches $13.22\%$ across the 192 paired comparisons. The range is 4.244--4.796 at 20 GeV with fixed mass and 0.787--0.872 at 50 GeV with running mass. Varying the unequal-size prescription gives a separate 2.1--2.7\% spread. Neither comparison estimates missing massive terms. The 12 GL56 endpoint comparisons of the integrated prescriptions change $R_C$ by at most $2.2\times10^{-5}$ relatively and the response contrast by at most $1.0\times10^{-4}$ absolutely, well below the differences among the prescriptions. The underlying local and integrated grids contain 144 and 48 pairs, respectively.

The reduction relative to incomplete G1 follows from the density and fluctuation factors. At 20 GeV with fixed mass and the KKS anchor, the density ratio $(A_3/A_4)^{14}=1.060577$ is close to unity, but the KKS angular ratio is 0.513013, giving a combined factor 0.544090. The spatial and size-asymmetry factors are 0.865726 and 0.995078. The corresponding KMS angular ratio is 0.493488. Thus, the change in the Gaussian normalization is primarily associated with angular and spatial fluctuations rather than the density alone. The classical KKS-C ratios at 20, 30, 40 and 50 GeV are 4.288, 2.425, 1.597 and 1.147 for fixed mass. The incomplete G1 ratios 9.68, 5.02, 3.14 and 2.18 become 4.539, 2.565, 1.687 and 1.210 after the factors are restored (4.103, 2.056, 1.249 and 0.846 for running mass). These values explain the comparison in Fig.~\ref{cross_kernel}.

\begin{table}[tbp]\centering\small
\caption{Geometric D4 fixed-mass real saddles and curvatures, GL40.}\label{tab:mr2saddles}
\begin{tabular}{rrrrr}\toprule
$E$ (GeV)&$c_3$&$c_4$&$k_3$&$k_4$\\\midrule
20&16.654&18.524&0.11823&0.09540\\
30&18.931&20.749&0.10630&0.08847\\
40&20.565&22.350&0.09953&0.08427\\
50&21.839&23.602&0.09501&0.08135\\\bottomrule\end{tabular}\end{table}

In Table~\ref{tab:mr2saddles}, the saturated sector selects smaller temporal separation. Across the eight reference P2 points the reweighting and displacement contributions to Eq.~\eqref{eq:moment_split} lie in $[-0.82,-0.63]$ and $[2.21,2.37]$, respectively. The fixed-coordinate contrast remains negative at the sampled shared coordinates. In the local and integrated factorized families the fixed-angular contrasts span 1.44--1.73 and 1.48--1.56, respectively. The orientation-scaled contrasts are about 1.50--1.60 in both. The common $-7/2$ shift of the Gaussian angular factors cancels from the contrast, whereas the Haar factor changes it in a configuration-dependent way. In contrast, the KKS amplitude proxy has a negative G1 difference ($-0.19$ to $-0.07$), yielding a 12.49--14.30\% count deficit for the KKS anchor and orientation. These differences reflect distinct response definitions rather than numerical uncertainty on one multiplicity.

\subsection{Temporal integration and contour limitations} Three distinct interaction diagnostics can be formed: the fixed-coordinate insertion $n_j(c_j)$, the ratio of local Gaussian weights obtained by separately optimizing the $X=AV$-inserted numerator and the uninserted denominator, and the matched derivative of the full weight. The matched derivative includes the stationary exponent and curvature: $\partial_\xi\ln\sigh_j^{\rm loc}=\partial_\xi\mathcal F_j-\dot k_j/(2k_j)$ at $\xi=1$, with $\dot c_j=-\partial_\xi\mathcal F_j'/k_j$. These diagnostics are inequivalent. Define $R_C^{\rm fin}=J_3(T)/J_4(T)$ for the finite-window integral (the common factor $E^{-2}$ cancels), and $R_C^{\rm Gauss}=\sigh_3^{\rm loc}/\sigh_4^{\rm loc}=R_C$ for the untruncated local temporal Gaussian evaluated with the same real-mode prescription. For a finite vertical window, we have
\begin{equation}
 J_j(T)=\int_{-T}^{T}dt\,e^{c_j+it}G_j(c_j+it),\quad Q_j(T)=\frac{J_j(T)}{e^{\mathcal F_j(c_j)}\sqrt{2\pi/k_j}},\quad \frac{R_C^{\rm fin}}{R_C^{\rm Gauss}}=\frac{Q_3}{Q_4}.
\end{equation}
Analytic powers, not powers of moduli, are continued from the real branch. For a quadratic exponent $Q_j(T)=\operatorname{erf}(T\sqrt{k_j/2})$, while the actual kernel does not need to have this form. At 50 GeV (fixed mass, GL24, $\lambda_r=25$), the $T=20$ integrals give $Q_3=1.001163$ and $Q_4=0.988981$, shifting the ratio from 1.192805 to 1.207498. The finite-window comparison is not a correction for an infinite physical contour. In particular, the correlated large-$r$ and large-$|t|$ region requires the separate analysis below.

Using the finite-window integral $J_j(T,\xi;c)$ defined in Sec.~\ref{sec:primary_counts}, the fixed-center and moving-center responses are explicitly
\[
 \mathcal M_j^{\rm fix}=\left.\frac{\partial_\xi J_j(T,\xi;c)}{J_j(T,\xi;c)}\right|_{\xi=1,c=c_j},\qquad
 \mathcal M_j^{\rm mov}=\left.\frac{d}{d\xi}\ln J_j(T,\xi;c_j(\xi))\right|_{\xi=1}.
\]
Here and below the arguments $(T,\xi;c)$ distinguish the temporal integral from the angular functions $J_j(X)$ in Appendix~\ref{app:theory}. The first response is the integral with insertion $X$ divided by $J_j$. The second contains the derivative of the center $\dot c_j=dc_j/d\xi|_{\xi=1}$. For a locally analytic contour with conjugation symmetry, the endpoint contribution gives
\begin{equation}
 \mathcal M_j^{\rm mov}=\mathcal M_j^{\rm fix}+2\dot c_j\,\mathrm{Im}[e^{c_j+iT}G_j(c_j+iT;1)]/J_j(T,1;c_j).
\end{equation}
The endpoint relation follows by applying $\partial_c f(c+it)=\partial_t f(c+it)/i$ to $f(s)=e^sG_j(s;\xi)$, provided no cuts are crossed. For the high-energy finite windows, stability is checked by halving the temporal step at GL24, changing the radial map at GL40, and increasing the real-mode quadrature to GL56. The direct recentered fugacity check at GL24 agrees within $4.6\times10^{-6}$ per sector. The lower-energy paths require explicit analytic continuation because the principal phase of the valley factor does not need to remain continuous.

For continuous analytic continuation, write $c_{\mathbb C}=c+it$ for the complex dimensionless temporal coordinate, $y=e^b$, $Z=\cosh a+(c_{\mathbb C}^2+r^2)/(2y)$, $q=\operatorname{arcosh}Z$ and $w=e^{-2q}$. For $c>0$, $\operatorname{Im}Z=ct/y$. The upper segment avoids the principal $\operatorname{arcosh}$ cut even for $\operatorname{Re}Z<0$. On the tracked sheet use
\begin{equation}
 V=6w H_V,\quad H_V=\frac{(1+3w)(1-w)-2qw(w+3)}{(1-w)^3},\qquad \log V=\log6-2q+\log H_V .
\end{equation}
Here $H_V$ is distinct from the hard correction $H$. On the sampled low-energy paths, $|H_V|\ge0.4117$ and $|\arg H_V|<0.631$. The lifted phase of $V$ reaches 3.50 radians. For the overlap $\omega=(3\pi/8)e^{-3q/2} F(q)$, the hypergeometric connection expansion is
\begin{align}
 F(q)&=\frac{32}{3\pi}+\frac{24w}{\pi}\sum_{k\ge0}\frac{(5/2)_k^2 w^k}{k!(k+1)!}L_k,\\
 L_k&=-2q-\psi(k+1)-\psi(k+2)+2\psi(k+5/2).
\end{align}
The connection formula and differential equation follow the standard hypergeometric identities \cite{DLMF}. Here $(a)_k=\Gamma(a+k)/\Gamma(a)$ is the rising Pochhammer symbol and $\psi(z)=d\ln\Gamma(z)/dz=\Gamma\prime(z)/\Gamma(z)$ is the digamma function (not a fermion wavefunction). The continuation uses $\log w=-2q$ rather than a reset principal logarithm. In the low-energy switching region, $|w|<0.039$; 32 terms suffice in the numerical evaluation. An independent ODE initialized on the real axis,
\begin{equation}
 F_{qq}=-2F_q+\frac{-8w F_q+9w F}{1-w},
\end{equation}
agrees with the connection series to $2.4\times10^{-13}$ relatively on 15 test points. Resetting the principal branch can differ by 40\% on these illustrative complex-function points, not in the integrated rate.

For $f_c(s)=e^sG_j(s)$, analyticity on a rectangle implies $J(c',T)-J(c,T)=2\int_c^{c'}dx\,\operatorname{Im} f_c(x+iT)$, where $J(c,T)$ denotes the vertical integral at center $c$. This relation tests the continuation by deforming a finite segment and including its connectors. For a displacement to $c'=21$, the maximum Gaussian-normalized residual is $5.1\times10^{-7}$ (GL24, temporal step 0.25). The ODE and connection-series checks, together with the endpoint derivative, support the finite-window contrasts in Table~\ref{tab:finite_response}. They do not establish absence of zeros or cuts throughout the continuous complex domain. In particular, the low-energy GL56 continuation and the global physical integration cycle are not certified.

\begin{table}[tbp]\centering\small
\caption{Fixed angular factor, D4. Direct finite moving-window contrasts. Low-energy $T=20$ entries use the lifted branch at GL40; high-energy entries use the inherited GL56 results. Dashes denote entries not reported in this table.}\label{tab:finite_response}
\begin{tabular}{rlrrrrr}\toprule
$E$&mass&GL&Gaussian&$T=8$&$T=12$&$T=20$\\\midrule
20&fixed&40&1.51216&--&--&1.51771\\
20&running&40&1.56223&--&--&1.56803\\
30&fixed&40&1.51072&--&--&1.51641\\
30&running&40&1.55746&--&--&1.56325\\
40&fixed&56&1.51017&1.51366&1.51509&1.51577\\
40&running&56&1.55470&1.55853&1.55971&1.56035\\
50&fixed&56&1.50990&1.51332&1.51477&1.51538\\
50&running&56&1.55282&1.55656&1.55775&1.55832\\\bottomrule\end{tabular}
\end{table}

To test the multiplicity interpretation of the fixed-angular response, expand the external sector in D1 at 50 GeV at a common finite contour. Using the complex temporal coordinate $c_{\mathbb C}$ defined above, write $G(c_{\mathbb C};\xi)=\sum_{n\ge0}\xi^n G_n(c_{\mathbb C})$, where $G\equiv G_4$ and
\[
 W_0\equiv e^{-X}W_4=C_{\rm inst}A^{21/2}V^{-7/2}\mathcal K_4 e^{-A-H},\qquad
 G_n(c_{\mathbb C})=\int d\Gamma\,W_0\frac{X^n}{n!}.
\]
Thus, $W_0$ is the external-sector integrand with the interaction exponential removed (the angular factor is held fixed), not the zero-flavor weight. All factors are evaluated at the same continued coordinates; $d\Gamma=r^2dr\,da\,db_y$. Each coefficient is integrated on that contour, $J_n(T)=\int_{-T}^{T}dt\,e^{c+it}G_n(c+it)$. With $J=J_4(T,1;c)$, the normalized coefficients are $p_n=J_n/J$. A termwise real saddle does not need to exist, so restricting the sum to terms having one would not represent this expansion.

The radial panels $[0,t]$, $[t,t+2c]$ and $[t+2c,\infty)$ for $t\ge0$ resolve the correlated large-separation region. The expansion through $n=100$ was evaluated on finite paths up to $T=100$ (GL24) and 80 (GL32). Normalization and first-moment identities are satisfied to $1.2\times10^{-15}$ and $2.5\times10^{-14}$, respectively, on 37 matched windows. These identities check the discretized expansion, not its physical interpretation. To resolve the individual coefficients at $T=60$, Table~\ref{tab:extended_terms} compares tensor, split-radial and composite-size-product quadratures. The GL40/56 rules use their respective real centers. The higher and mixed rules use $c=23.60191786$ from GL56. The composite-$b$ rule uses two 48-point panels and a radial map scale of 40 instead of 25. The quadratures use SciPy and NumPy~\cite{SciPy,NumPy}. The cancellation ratio
\begin{equation}
 \mathcal C_n=\frac{\int_{-T}^{T}dt\int d\Gamma\,|e^{c+it}W_0 X^n/n!|}{|J_n(T)|}.
\end{equation}
measures the sensitivity to cancellation of complex contributions, not a rigorous error estimate. The nine rules are reproduced by an alternative lifted-series implementation (maximum difference from the displayed coefficients $4.8\times10^{-8}$). This numerical evidence is restricted to the specified finite paths.
\begin{table}[tbp]\centering\small
\caption{D1 external-sector selected normalized coefficients $p_n=J_n/J$ at 50 GeV, $T=60$. Orders are $(N_a,N_b,N_r)$; in the split-$r$ rule the last order is per panel. In the composite-$b$ rule, 96 nodes are split into two panels. Temporal step 1 except where indicated.}\label{tab:extended_terms}
\begin{tabular}{lrrrrr}\toprule
Rule & $p_6$ & $p_7$ & $p_8$ & $p_9$ & $\mathcal C_7$\\\midrule
GL40&-0.0057370&-0.0134321&0.0551380&0.1471696&31.3\\
GL56&-0.0030677&-0.0083805&0.0298094&0.1617471&50.3\\
GL72&-0.0028577&-0.0090266&0.0306478&0.1619510&46.7\\
GL88&-0.0028615&-0.0090166&0.0306334&0.1619550&46.8\\
72/88/40 split $r$&-0.0028615&-0.0090166&0.0306334&0.1619550&46.8\\
48/96/48 composite $b$&-0.0028605&-0.0090162&0.0306331&0.1619548&46.8\\
40/88/40&-0.0028718&-0.0090118&0.0306365&0.1619533&46.8\\
88/40/40&-0.0057370&-0.0134321&0.0551380&0.1471696&31.3\\
40/88/40, $\Delta t=0.5$&-0.0028718&-0.0090118&0.0306365&0.1619533&46.8\\
\bottomrule\end{tabular}\end{table}
The high-order result $p_7=-0.00901658$ is negative despite the positive integrated first response. The cancellation ratio is $\mathcal C_7=46.8$ ($\mathcal C_6=113.4$). The GL72/88 difference in $p_7$ is $1.01\times10^{-5}$, while split-radial and composite-$b$ rules differ from GL88 by $8.6\times10^{-11}$ and $3.4\times10^{-7}$. The mixed orders show that resolving the size product is more important here than increasing the order in size asymmetry or radial separation alone. The $T=40$ to 60 shift at GL88 is $2.93\times10^{-6}$. These changes are much smaller than $|p_7|$, as are the time-step changes. The negative sixth and positive eighth and ninth coefficients likewise persist. Consequently, the signed coefficients on this finite contour cannot be treated as a non-negative multiplicity distribution.

The GL88 response of 10.732395 remains 13.8\% above KMS's 9.43 despite agreement in the D1 production rate. Varying the temporal coordinate to force agreement in the fixed-coordinate moment would violate stationarity. The exact published implementation and domains are unavailable, and the discrepancy is not removed by increasing the real-mode integration order. No absolute multiplicity correction is inferred.

For the infinite-contour limit, along $r=|t|+s$ for bounded $s$ and fixed sizes, $z\sim |t|$, $V\sim z^{-2}$ and $\omega\sim z^{-3/2}$. The fixed angular Gaussian term has radial factor $r^2V^{n-7/2}\omega^{2j}\sim |t|^{9-3j-2n}$. The external terms decay as $|t|^{-3-2n}$ and saturated terms as $|t|^{-2n}$. The saturated $n=0$ strip is not absolutely jointly integrable. Exchanging integrations or taking the sum through the infinite-contour limit therefore requires further justification. For the direct Haar factor $J(0)=1$, the corresponding small-$X$ strip scaling becomes $|t|^{2-3j-2n}$ (with the angular interaction expanded in the same formal fugacity). For $j=3,n=0$, this is $|t|^{-7}$. This removes the specific asymptotic Gaussian obstruction within that ansatz, not a proof of global convergence or the physical integration cycle. No infinite Haar contour or cut-resolved term probabilities are established.

\subsection{Mass, running and hadronic weighting} For the P2 gauge anchor, we vary the mass insertion scale to $\mu_m=\kappa_m\mu_R$, $\kappa_m=1/\sqrt2,1,\sqrt2$. We also solve the two-loop gauge and mass running equations with $\alpha_s(1\,\mathrm{GeV})=0.416$ and $m(m_0)=m_0$, keeping the original leading density form. This is a running-only diagnostic, not a two-loop instanton density calculation or a threshold-matched theory. At 20--50 GeV, the fixed-to-running ratio changes by 11.0--43.4\%, the mass-scale shift up changes $R_C$ by $-12.7$ to $-10.0\%$, and the shift down by $+12.6$ to $+17.1\%$. The two-loop running-only ratio relative to the one-loop running result changes by about $-0.1$ to $+2.8\%$ at GL32. These changes are not combined with the separate factorized kernel spread. All five tested running/mass prescriptions at each energy retain positive Gaussian interaction contrasts (1.509--1.571 at GL32/40). Full RG matching remains outside this calculation.

\begin{table}[tbp]\centering\small
\caption{Same D4 domain and local Gaussian temporal magnitude: $R_C$ for the one-loop reference and two-loop mass-only/hybrid variants at old ($m_0$) and new (1 GeV) coupling anchors.}\label{tab:rg_provenance}
\begin{tabular}{rr r r r r r}\toprule
$E$ (GeV)&GL&1L&Old mass&Old hybrid&New mass&New hybrid\\\midrule
20&32&4.055577&3.898104&4.023934&3.912414&4.170686\\
20&40&4.055576&3.898104&4.023934&3.912414&4.170686\\
30&32&2.024437&1.872574&1.983273&1.886057&2.053704\\
50&32&0.831243&0.742471&0.802919&0.750190&0.830610\\
50&40&0.831249&0.742509&0.803199&0.750225&0.830920\\
\bottomrule\end{tabular}\end{table}

At two loops, the choice of coupling boundary is also relevant. The $m_0$-scale anchor $\alpha_s(m_0)=0.3671096965$ is equivalent to the 1 GeV anchor only at one loop; two-loop evolution of the latter gives $\alpha_s(m_0)=0.3591225$. At fixed $N_f=4$ the evolution equations are
\begin{equation}
 \frac{dA}{d\ln\mu}=2\beta_0+2\beta_1/A,\qquad
 \frac{d\ln m}{d\ln\mu}=-\gamma_0/A-\gamma_1/A^2,
\end{equation}
with $\beta_0=25/3$, $\beta_1=154/3$, $\gamma_0=8$ and $\gamma_1=404/3-160/9$ \cite{BW,ChetyrkinMass,CKS,RunDec}. Both choices fix $m(m_0)=m_0$. In the ``mass only'' comparison, the one-loop gauge kernel is held fixed; in the ``hybrid'' comparison, the running $A$ is also used in the density, valley exponent and hard term. Table~\ref{tab:rg_provenance} refers to the same D4 domain throughout: the columns labeled Old and New refer to the $m_0$ and 1 GeV anchors, respectively. The mass-only and hybrid changes differ between these anchors. For example, the new-anchor hybrid varies the ratio by $-0.08$ to $+2.84\%$. Across the paired comparisons, the interaction contrast remains positive (1.551--1.580). This stability is conditional on the leading kernel and is not a matched two-loop uncertainty.

In the real measure, at 20 GeV, the weighted median of $m_cR$ is of order one. In the GL40 real-saddle diagnostic, 9.08\% of the fixed-mass saturated measure and 10.17\% of the external measure have at least one $m_0\rho_i>1$. Essentially, all have $m_0 R>1$. The joint diagnostic $\as<0.3$, $m_c\rho,m_c\bar\rho<1$, $m_cR<1$ contains zero sampled fixed-mass weight and only 1.11\% of the running-insertion saturated measure. These are normalized real-measure diagnostics, not probabilities on physical cuts. The phase-space ratios for the KKS mean are 0.157, 0.321, 0.451 and 0.549 at 20--50 GeV. For the P2 external interaction mean, they are 0.089, 0.210, 0.324 and 0.420. These tests omit massive LSZ factors, determinants and correlations and are neither a correction nor a bound.

For hadronic weighting, we use sampled CT18NNLO central-member entries (120 gluon entries, 12 $x$ knots and ten $Q$ scales) \cite{CT18grid}, not official LHAPDF interpolation. The seven directly evaluated energies span 20--50 GeV. Holding the partonic renormalization prescription fixed, we compare $Q=E$, a common inverse-size scale $Q=\langle\mu_R\rangle_{4,c_4}$, and a node-dependent inverse-size insertion. In the latter,
\begin{equation}
 \widetilde G_j(r_0,E)=\int_{\mathcal D}\dd G_j\,\mathcal L'_{gg}(\tau,\max[\mu_R,Q_{\rm floor}]),\label{eq:node_lum}
\end{equation}
where $\dd G_j$ is the integrand measure of Eq.~\eqref{eq:G}. The two inverse-size prescriptions use $Q_{\rm floor}=1.65924$ GeV, the lowest sampled scale. For Eq.~\eqref{eq:node_lum}, we re-solve both temporal saddles and curvatures and multiply by $2E/s$ only. This is a stipulated insertion, not a factorization theorem. It differs from the energy-dependent average inverse-size scale used in the ATLAS generator.

\begin{table}[tbp]\centering\small
\caption{Formal summed weights $\Sigma$ (mb) and conditional $F_{4,pp}$ for $20\le E\le50$ GeV, using sparse CT18NNLO luminosities. The two inverse-size choices use the sampled scale floor.}\label{tab:threescales}
\begin{tabular}{lrrrr}\toprule
 & $\Sigma$ fixed & $\Sigma$ run & $F_{4,pp}$ fixed & $F_{4,pp}$ run\\\midrule
Hard &191.696&171.804&0.21155&0.23604\\
P2 mean inverse &8.274&7.351&0.22603&0.25442\\
Node-dependent &8.728&7.691&0.22360&0.25376\\\bottomrule
\end{tabular}\end{table}
Table~\ref{tab:threescales} shows that changing the common inverse-size scale to the hard scale changes the summed weight by factors of 23.17 and 23.37, but the fractions by only 1.45 and 1.84 percentage points, respectively. The node-dependent result lies close to the common inverse result in composition. The large formal weights are warnings about low-mass normalization, not credible exclusive $pp$ cross sections. An inclusive subprocess rate may count more than one subprocess per event. Exceeding the total cross section is not by itself a unitarity proof. The changes correspond to 6.4 and 7.2\% relative to the common-inverse fractions and characterize only the dependence on the stipulated scale.

To isolate the effect of kinematics after hadronic weighting, we multiply the already evaluated external spectrum by $D_{\rm PS}(E)$, without changing its saddles or $I_3$. The node-dependent fixed-mass fractions at lower bounds 20, 30 and 40 GeV change from 0.224, 0.325, 0.405 to 0.041, 0.115, 0.197 with the P2-mean diagnostic. The running values change from 0.254, 0.387, 0.486 to 0.048, 0.145, 0.255. This illustrates sensitivity, not a corrected or bounded physical fraction. 

A second comparison folds the KKS-C ratio with the published KKS external production spectrum. For identical sparse luminosities and KKS inverse-size scale, the fixed-mass fractions at lower bounds 20, 30 and 40 GeV are 0.234, 0.335 and 0.415 (KKS-C), compared with 0.226, 0.326 and 0.405 (P2). The running-mass fractions are 0.261, 0.393 and 0.493 versus 0.254, 0.386 and 0.485. This transfer of the classical ratio does not establish a new KKS rate. Since the G1/G2 and alternative-orientation spectra have not been folded, the partonic spread is not a hadronic uncertainty band. The inverse-size scale in Table~\ref{tab:threescales} is the P2 mean, whereas Table~\ref{tab:kks_reference} uses the KKS tabulated size. The differing external weights of 1.87 and 1.66 mb therefore refer to different scales.

The formal common-luminosity comparison in Table~\ref{tab:kks_reference} gives KKS-to-P2 external-weight ratios of about 2.7--4.4. The linear-$\hat s$ interpolation gives 4.14 and 4.36 for the inverse and hard scales, respectively. KKS's published 6.32 mb uses NNPDF3.1 NNLO and $E>20$ GeV, whereas ATLAS quotes a generator-level benchmark of about 0.23 mb \cite{KKS,ATLAS}. These numbers are based on different prescriptions, and the actual ATLAS production table and run card are unavailable. No rescaling of the ATLAS signal follows from this comparison.

For the parton-luminosity interpolation, let $h_g(x,Q)=xg(x,Q)$ be the tabulated momentum-weighted gluon distribution. We use PCHIP (piecewise cubic Hermite interpolating polynomial), a shape-preserving interpolation with continuous first derivatives, on the positive knots in $(\ln x,\ln h_g)$, and continue linearly in $x$ from the final knot to $h_g(1)=0$. The ten scales span 1.65924--54.6864 GeV. The luminosity integral in Eq.~\eqref{eq:hadron_lumi} is partitioned at the direct and reflected knots and integrated with GL64 (GL128 comparison). PCHIP is also applied to $\ln\mathcal L'_{gg}$ in $\ln Q$ and to the logarithms of the positive spectra at seven knots in $\ln E$, with no energy extrapolation. The ordered-beam Jacobian is $1/x$, without an additional factor of $1/2$. For example, $g=x^{-a}$ gives $\mathcal L'=\tau^{-a}\ln(1/\tau)$.

Interpolation dominates the numerical error of this sparse representation: log-linear $x$ and $Q$ interpolations change sampled luminosities by up to 5.60 and 8.36\%, and removing an interior scale slice changes them by up to 12.41\%. Re-solving the weighted saddle instead of retaining the original one changes individual weights by up to 4.51\%. The GL40/56 comparison across seven energies and three sector/mass choices changes weighted rates by at most 0.081\%. Using four instead of seven energy knots shifts $F_{4,pp}$ by at most 0.039 percentage points. For reproducibility, the companion archive records a transcription difference at one of the 120 source entries ($x=0.83095$, $Q=54.6864$ GeV, correct $xg=7.37911021\times10^{-5}$ instead of $7.37911330\times10^{-5}$). Its effect on the tested luminosities is below $2.6\times10^{-11}$, relatively. The tabulated results retain the original input, with the corrected source value provided separately. These comparisons cannot replace the official PDF grid and its uncertainty members.

The KKS production reference uses its published Table~1 and inverse size interpolated linearly in $E$ with the same sparse scale floor. Between rate knots, we use either the KKS linear-in-$\hat s$ interpolation or a local power, $\hat\sigma_i(E/E_i)^{\ln(\hat\sigma_{i+1}/\hat\sigma_i)/\ln(E_{i+1}/E_i)}$. The P2 spectrum instead uses its own seven-energy log-PCHIP interpolation. Table~\ref{tab:kks_reference} compares the two production weights with the same luminosity.
\begin{table}[tbp]\centering\small
\caption{Formal reference weights (mb) over 20--50 GeV with identical sparse CT18NNLO luminosities. The inverse scale is the KKS tabulated-size prescription. These are not ATLAS rates.}\label{tab:kks_reference}
\begin{tabular}{lrr}\toprule
Scale / KKS interpolation&KKS&P2 $I_4$\\\midrule
Inverse / local power&4.4547&1.6621\\
Inverse / linear $\hat s$&6.8882&1.6621\\
Hard / local power&109.4050&40.5528\\
Hard / linear $\hat s$&176.8806&40.5528\\\bottomrule\end{tabular}\end{table}

\section{Conditional flavor-count design}\label{app:measurement}
We derive the conditional counting criterion of Sec.~\ref{sec:frontier} and distinguish tag-only separation from joint information and finite-sample power.

\subsection{Selected charm probabilities and joint information}
Let $T\in\{0,1\}$ indicate whether an event contains at least one reconstructed charm tag, and let $\mathcal S$ denote the topology selection. If $q=P(T=1)$ and $A=P(\mathcal S)>0$, the intersection bounds $\max(0,q+A-1)\le P(T=1,\mathcal S)\le\min(q,A)$ imply
\[
 \max(0,(q+A-1)/A)\le P(T=1\mid\mathcal S)\le\min(1,q/A).
\]
The selection probability $A$ is distinct from the coupling variable. Inclusive data thus do not fix $q_3,q_4$ in Eq.~\eqref{eq:hf_contrast}.

For the external-charm reference, let $\tilde f_i$ be normalized ordinary-$pp$ species fractions, $\mathrm{BR}_i$ the branching fraction and $\epsilon_i$ the channel response. The single-slot tag probability is $r=\sum_i\tilde f_i\mathrm{BR}_i\epsilon_i$, and $h=\tilde f_{J/\psi}$ is taken as a shared hidden-charm probability. Conditional independence of the two open-charm slots then gives $q_4^{\rm ref}=(1-h)[1-(1-r/(1-h))^2]=2r-r^2/(1-h)$. This construction uses the rounded ALICE fractions (in percent) $38.2,19.1,6.1,16.8,9.9,9.6,0.37$ for $D^0,D^+,D_s^+,\Lambda_c^+,\Xi_c^0,\Xi_c^+,J/\psi$ (Table~7 of Ref.~\cite{ALICE}). The first four species are tagged in the channels of Sec.~\ref{sec:soft_charm}, with branching fractions $3.95,9.38,2.22,6.28\%$, respectively (Table~1 of Ref.~\cite{ALICE}). The others are untagged. Taking a common $\epsilon_i=0.20$ in these channels gives $q_4=0.0178703$. Its transfer to the selected population is stipulated, not inferred from the inclusive measurement.

Let $X$ denote additional reconstructed topology or event-scale observables (not the interaction insertion). Let $P(T,X)$ and $Q(T,X)$ be normalized joint probability laws for two fixed hypotheses. The Kullback--Leibler (KL) divergence is $D(P\Vert Q)=\mathbb E_P[\ln(dP/dQ)]$ when $P$ is absolutely continuous with respect to $Q$ (infinite otherwise). Factorizing each joint law into its marginal and conditional laws gives the KL chain rule,
\[
 D(P(T,X)\Vert Q(T,X))=D(P(T)\Vert Q(T))+
 \mathbb E_{P(T)}D(P(X\mid T)\Vert Q(X\mid T)).
\]
The expectation $\mathbb E_{P(T)}g(T)=\sum_{t=0}^1P(T=t)g(t)$ is over the marginal tag law under $P$. Nonnegativity of the conditional divergence means that retaining $X$ cannot reduce KL separation for fixed hypotheses. A gain after nuisance profiling requires joint differential templates.

\subsection{Likelihood separation and counting power}
Consider $N$ independent Bernoulli trials with a common tag probability under each of $H_4$ and $H_{34}$. The Bernoulli KL divergence is $D(p\Vert q)=p\ln(p/q)+(1-p)\ln[(1-p)/(1-q)]$. The expected log-likelihood ratios in favor of the true hypothesis are $ND(p_4\Vert p_{34})$ and $ND(p_{34}\Vert p_4)$, respectively. Requiring the square root of twice each expectation to reach a chosen dimensionless index $Z_*$ gives
\begin{equation}
 N_{\rm both}=\left\lceil\frac{Z_*^2}{2\min[D(p_4\Vert p_{34}),D(p_{34}\Vert p_4)]}\right\rceil .
\end{equation}
This expected separation criterion is not an observed significance or a specified test power. As $p_4-p_{34}$ tends to zero at fixed interior probabilities, the required count diverges inversely with the squared contrast.

For central background probability $b$, vary the background in $[b-\delta_b,b+\delta_b]\cap[0,1]$ independently under each hypothesis, with absolute half-width $\delta_b$. This gives endpoints $p_4^\pm=p_4\pm(1-f)\delta_b$ and $p_{34}^\pm=p_{34}\pm(1-f)\delta_b$ when no clipping is needed (otherwise use the endpoints obtained from the clipped background interval). For $0\le\eta_c=q_3/q_4\le1$, the ordering is $p_4\ge p_{34}$. The untruncated intervals intersect when $2(1-f)\delta_b\ge|p_4-p_{34}|$. If disjoint, the closest pair is $p_4^-$ and $p_{34}^+$. Both directed divergences attain their minima there: for $p>q$, $\partial_p D(p\Vert q)=\ln[p(1-q)/(q(1-p))]>0$ and $\partial_q D(p\Vert q)=(q-p)/(q(1-q))<0$, with the same monotonic ordering for the reverse divergence. The worst-case separation is therefore
\begin{equation}
 Z_{\min}=\begin{cases}
 0,&p_4^-\le p_{34}^+,\\
 \sqrt{2N\min\{D(p_4^-\Vert p_{34}^+),D(p_{34}^+\Vert p_4^-)\}},&p_4^->p_{34}^+.
 \end{cases}
\end{equation}
This is an adversarial interval criterion, not a likelihood with a Gaussian constraint on $b$ or an experimental profile likelihood. Figure~\ref{frontier} uses $N=32789$ and $\delta_b=0,10^{-4},1.5\times10^{-4}$.

For the reference in Table~\ref{tab:tag}, the ATLAS fitted yields $S=3941.95$ and $B=28786.90$ give $f=S/(S+B)=0.120443$. At 30 GeV, the fixed-mass ratio is $R_C=2.533221$. Taking equal acceptances, $b=0.005$ and the above $q_4$ fixes the two Bernoulli laws. The alternative fractions use $t=1.9/2.3$ from the EPOS-only closure study in Appendix B of Ref.~\cite{ATLAS}: $tf$ at fixed total yield, or $tf/(1-f+tf)$ at fixed background. These choices vary the assumed signal fraction, not the ATLAS likelihood. The table uses the rounded $q_4=0.0178703$. Keeping all digits from the species inputs changes the fixed-total $q_3=b$ count by one.
\begin{table}[tbp]\centering\small
\caption{Conditional Bernoulli design at $Z_*=3$, fixed nuisance inputs. These counts are not experimental sensitivity.}\label{tab:tag}
\begin{tabular}{lrrr}\toprule
Fraction prescription&$f$&$N_{\rm both}$ ($q_3=0$)&$N_{\rm both}$ ($q_3=b$)\\\midrule
Nominal&0.120443&22589&44666\\
Fixed total&0.099496&32152&63325\\
Fixed background&0.101625&30912&60907\\\bottomrule\end{tabular}\end{table}

For exact counting power, define $K=\sum_{i=1}^N T_i$, with $T_i$ the binary tag in trial $i$. At fixed tag probability $p$, $K\sim\operatorname{Binomial}(N,p)$, with probability mass $\Pr_p(K=k)=\binom{N}{k}p^k(1-p)^{N-k}$ for $k=0,\ldots,N$. Let $\Phi(z)=(2\pi)^{-1/2}\int_{-\infty}^z\exp(-u^2/2)\,du$ be the standard normal cumulative distribution function. $\Phi(3)$ is its value at three standard deviations and $1-\Phi(3)\simeq1.35\times10^{-3}$ is the one-sided reference test size. For $N=32789$ and $q_3=0$, exact binomial tails give rejection regions $K\ge205$ (reject $H_{34}$ in favor of $H_4$) and $K\le171$ (reject $H_4$ in favor of $H_{34}$), each with size at most $1-\Phi(3)$ and powers of 75.7\% and 72.0\%, respectively. The target KL index is thus not a power requirement.

The same reference illustrates a more basic degeneracy: for $q_3=0$ the background-only probability $p_B=b$ and the two signal-hypothesis probabilities are $(p_B,p_{34},p_4)=(0.005000,0.005007,0.006550)$, with $p_{34}-b=6.96\times10^{-6}$. In Fig.~\ref{frontier}(a), increasing $\eta_c$ from zero to 0.5 raises the independent-trial requirement from $2.26\times10^4$ to $9.45\times10^4$. At $N=32789$, the one-at-a-time conditions in Fig.~\ref{frontier}(b) are $\eta_c\lesssim0.164$ (or $q_3\lesssim0.00293<b$), $a_s=A_3/A_4\gtrsim0.591$, and $\delta_b\lesssim0.0151$ percentage points. They are not simultaneous guarantees: $a_s=0.5$, $\eta_c=0.25$ and $\delta_b=10^{-4}$ together give $Z_{\min}=1.67$. At $q_3=b$, the nominal design requires 44666 trials.

The ATLAS event count is not a calibrated independent sample. Its 7.4\% acceptance times efficiency pertains to the $S_T$ window, not the full classifier selection~\cite{ATLAS}. The TC-LVT loose selection (seed above 1.5 GeV and vertex transverse momentum above 3 GeV in a bottom-enriched sample)~\cite{ATLASSV}, the public \texttt{SoftBFinderToolCfg} (0.5 GeV track threshold and two-track vertices)~\cite{ATLASNVSI}, and the ATLAS $D^\pm,D_s^\pm$ measurement in $12<p_T<100$ GeV using $\phi(\mu^+\mu^-)\pi^\pm$~\cite{ATLASD} motivate complementary methods, but do not calibrate a low-momentum charm-tag response. The primary topology tracks have $p_T>0.5$ GeV \cite{ATLAS}. Availability of displaced daughters remains unverified. A luminosity or sensitivity estimate requires a calibrated effective trial rate, joint response and background model.

\bibliography{main}
\end{document}